\documentclass[aps,prl,reprint,superscriptaddress,floatfix,nobibnotes,longbibliography]{revtex4-2}
\usepackage[T1]{fontenc}
\usepackage{amsmath,amssymb,mathtools,amsthm}
\usepackage{booktabs,stmaryrd}
\mathtoolsset{showonlyrefs}
\usepackage{graphicx}
\usepackage{times}
\usepackage{xcolor}
\usepackage[colorlinks=true,citecolor=teal,linkcolor=teal,urlcolor=teal]{hyperref}
\usepackage{tikz}
\usepackage{tikz-cd}
\usetikzlibrary{backgrounds}
\usepackage{pgfplots}
\pgfplotsset{compat=1.18, set layers=standard}

\newcommand{\code}[1]{[\![#1]\!]}
\theoremstyle{plain}

\begin{document}
\title{High-fidelity in-place preparation of logical states in qLDPC codes for universal computation}

\author{Boren Gu}
\thanks{These authors contributed equally to this work.}
\affiliation{Dahlem Center for Complex Quantum Systems, Freie Universit\"at Berlin, 14195 Berlin, Germany}

\author{Yanyan Chen}
\thanks{These authors contributed equally to this work.}
\affiliation{State Key Laboratory of Surface Physics, Institute of Nanoelectronics and Quantum Computing, and Department of Physics, Fudan University, Shanghai 200433, China}

\author{Xinyang Yu}
\thanks{These authors contributed equally to this work.}
\affiliation{State Key Laboratory of Surface Physics, Institute of Nanoelectronics and Quantum Computing,
and Department of Physics, Fudan University, Shanghai 200433, China}

\author{Zhihao Zhang}
\affiliation{State Key Laboratory of Surface Physics, Institute of Nanoelectronics and Quantum Computing,
and Department of Physics, Fudan University, Shanghai 200433, China}

\author{Jens Eisert}
\email{jense@zedat.fu-berlin.de}
\affiliation{Dahlem Center for Complex Quantum Systems, Freie Universit\"at Berlin, 14195 Berlin, Germany}

\author{Arthur Pesah}
\email{arthur.pesah@fu-berlin.de}
\affiliation{Dahlem Center for Complex Quantum Systems, Freie Universit\"at Berlin, 14195 Berlin, Germany}

\author{Xiaopeng Li}
\email{xiaopeng_li@fudan.edu.cn}
\affiliation{State Key Laboratory of Surface Physics, Institute of Nanoelectronics and Quantum Computing,
and Department of Physics, Fudan University, Shanghai 200433, China}

\begin{abstract}
Gate teleportation offers a route to addressable universal computation in high-rate quantum low-density parity-check codes, but it requires suitable logical resource states within a single resource block. Preparing and transferring these inhomogeneous states can incur substantial overhead, creating a bottleneck for logical computation even when the code provides an efficient quantum memory. In this work, we introduce in-place escape, which addresses this bottleneck by transferring an arbitrary logical state from separate code patches into a shared block by measuring the target stabilisers on the same data qubits. We establish conditions for this transfer to preserve logical information in general stabiliser codes and derive an exact expression for the escape distance against incoming data errors under ideal measurements. These conditions guide the construction of Abelian and non-Abelian two-block group-algebra codes whose clustered logical $X$ and $Z$ operators are inherited from the patches, allowing resources prepared by different methods to be combined while preserving entanglement between them. Ten distance-five colour-code patches yield a $\code{170,10,17}$ code, while four distance-seven quantum Golay patches yield a $\code{92,4,13}$ code, in both cases retaining the full patch distance during escape. These resource blocks enable $T$, $S$ and controlled-$Z$ layers with one or two transversal CNOTs and logical $Z$ readouts. Three transversal CNOT layers with stabiliser resources suffice for Hadamard gates, completing an addressable universal gate set. Exact end-to-end non-Clifford simulations of preparation and in-place escape into a $\code{170,10,17}$ block yield logical error rates near $10^{-10}$ per logical $|T\rangle$ state under circuit-level depolarising noise at $p=10^{-3}$, with spacetime costs as low as $1.89\times10^4$ qubit$\cdot$layers per output.
\end{abstract}

\maketitle

Fault-tolerant quantum computation relies on the ability to prepare high-fidelity logical states and implement reliable logical gates~\cite{GottesmanNewReview,Roads,MindTheGaps}. While transversal gates provide a particularly efficient means of implementing fault-tolerant operations, they cannot form a universal gate set for any quantum error-correcting code~\cite{EastinKnill}. A common strategy for implementing the missing gates is to prepare suitable logical resource states and consume them through gate teleportation. For example, the states $|Y\rangle=S|+\rangle$ and $|T\rangle=T|+\rangle$ enable the implementation of $S$ and $T$ gates, respectively, using a transversal CNOT between identically encoded CSS blocks, logical readout and outcome-dependent corrections. The fidelity of these resources is crucial, as logical errors can propagate to the data even through an ideal teleportation circuit.

The preparation of high-fidelity logical resources depends on the nature of the target state. Logical stabiliser states can be prepared fault-tolerantly by encoding followed by verification, while magic states can be obtained through distillation~\cite{bravyi2005universal, bravyi2012magic, campbell2017unified, haah2017magic, knill2004faulttolerant} or by exploiting transversal non-Clifford gates available in other codes \cite{beverland2021cost, bombin2014gauge, bombin2016dimensional, kubica2015universal, li2026transversal, tan2025singleshot}. More recently, magic state cultivation has demonstrated substantial reductions in spacetime overhead by progressively growing and verifying a single magic state~\cite{Gidney2024Cultivation,Sahay2026FoldTransversal,vaknin2026high}. Much of this advantage stems from performing verification and post-selection while the code is still small, thereby reducing the average cost of failed preparation attempts. The resulting high-fidelity state is subsequently switched to the computational code in a process known as \emph{escape}.

\begin{figure}[t]
\centering
\definecolor{ipInk}{HTML}{13233A}
\definecolor{ipEdge}{HTML}{4B5E72}
\definecolor{ipOutline}{HTML}{8197A8}
\definecolor{ipBulk}{HTML}{33465C}
\definecolor{ipMist}{HTML}{EEF2F6}
\definecolor{ipBlue}{HTML}{B5DAF0}
\definecolor{ipGreen}{HTML}{CDEBD9}
\definecolor{ipGold}{HTML}{F3ECBA}
\definecolor{ipTeal}{HTML}{2A6E73}
\definecolor{ipDivider}{HTML}{7FA3AA}
\definecolor{ipOrange}{HTML}{C4570F}
\resizebox{\columnwidth}{!}{%
\begin{tikzpicture}[x=1bp,y=-1bp,line join=round,line cap=butt,
  retained/.style={fill=ipInk,draw=ipInk,line width=.4bp},
  added/.style={fill=white,draw=ipInk,line width=.6bp},
  measured/.style={fill=white,draw=ipBulk,line width=.55bp,dash pattern=on .66bp off .66bp},
  boundary/.style={draw=ipTeal,line width=1bp,line join=miter},
  support ring/.style={draw=ipOrange,fill=white,line width=.9bp},
  mesh/.style={draw=ipEdge,line width=.5bp,line cap=rect},
  every node/.style={inner sep=0pt,outer sep=0pt,text=ipInk,font=\fontsize{9}{11}\selectfont}]
\newcommand{\ipPlace}[2]{%
  \foreach \xx/\yy [count=\ii from 0] in {#2}{\coordinate (#1-\ii) at (\xx,\yy);}}
\newcommand{\ipSeed}[1]{%
  \fill[ipBlue]  (#1-2)--(#1-5)--(#1-6)--(#1-1)--cycle;
  \fill[ipGreen] (#1-1)--(#1-6)--(#1-3)--(#1-0)--cycle;
  \fill[ipGold]  (#1-3)--(#1-6)--(#1-5)--(#1-4)--cycle;}
\newcommand{\ipFull}[1]{%
  \fill[ipBlue]  (#1-8)--(#1-11)--(#1-14)--(#1-7)--cycle;
  \fill[ipGreen] (#1-7)--(#1-14)--(#1-16)--(#1-15)--(#1-9)--(#1-4)--(#1-5)--(#1-2)--cycle;
  \ipSeed{#1}%
  \fill[ipGold]  (#1-9)--(#1-15)--(#1-12)--(#1-10)--cycle;
  \fill[ipGold]  (#1-11)--(#1-13)--(#1-16)--(#1-14)--cycle;
  \fill[ipBlue]  (#1-13)--(#1-12)--(#1-15)--(#1-16)--cycle;}
\ipPlace{A}{76.188/74.863,62.637/74.863,49.086/74.863,70.223/66.754,%
  64.459/58.917,56.904/66.754,63.258/69.426,35.535/74.863,%
  21.983/74.863,58.886/51.34,53.493/44.009,30.265/66.754,%
  46.007/51.34,38.268/58.917,41.598/68.755,53.268/56.999,%
  47.507/62.802}
\ipPlace{B}{83.159/72.129,77.11/64.112,71.262/56.363,90.354/64.112,%
  97.308/56.363,84.285/56.363,83.918/61.5,65.608/48.869,%
  60.136/41.618,104.033/48.869,110.541/41.618,72.737/41.618,%
  97.94/41.618,85.338/41.618,75.214/48.869,94.427/48.869,%
  84.82/48.869}
\ipPlace{C}{143.944/74.863,130.393/74.863,116.841/74.863,136.821/66.754,%
  129.937/58.917,123.501/66.754,130.237/69.426,103.29/74.863,%
  89.739/74.863,123.281/51.34,116.841/44.009,96.862/66.754,%
  110.402/51.34,103.746/58.917,108.481/68.755,118.472/56.999,%
  113.54/62.802}
\ipPlace{D}{150.524/72.129,143.329/64.112,136.375/56.363,156.573/64.112,%
  162.421/56.363,149.398/56.363,149.765/61.5,129.65/48.869,%
  123.142/41.618,168.075/48.869,173.547/41.618,135.743/41.618,%
  160.946/41.618,148.345/41.618,139.256/48.869,158.469/48.869,%
  148.863/48.869}
\ipPlace{E}{157.495/74.863,171.046/74.863,184.597/74.863,163.46/66.754,%
  169.224/58.917,176.779/66.754,170.425/69.426,198.148/74.863,%
  211.7/74.863,174.797/51.34,180.19/44.009,203.418/66.754,%
  187.676/51.34,195.415/58.917,192.085/68.755,180.415/56.999,%
  186.176/62.802}
\ipPlace{F}{75.711/80.428,62.001/80.428,48.291/80.428,67.996/89.024,%
  60/97.934,54.041/89.024,61.35/86.124,34.581/80.428,%
  20.87/80.428,51.707/107.175,43.1/116.766,26.129/89.024,%
  37.233/107.175,31.58/97.934,38.69/86.846,47.249/100.212,%
  42.912/93.439}
\ipPlace{G}{82.364/83.259,74.723/91.958,66.801/100.976,88.762/91.958,%
  95.396/100.976,81.098/100.976,81.53/94.928,58.583/110.332,%
  50.052/120.044,102.277/110.332,109.42/120.044,64.894/120.044,%
  94.578/120.044,79.736/120.044,69.507/110.332,91.354/110.332,%
  80.43/110.332}
\ipPlace{H}{89.421/80.428,103.131/80.428,116.841/80.428,95.908/89.024,%
  102.631/97.934,109.864/89.024,102.969/86.124,130.552/80.428,%
  144.262/80.428,109.604/107.175,116.841/116.766,137.775/89.024,%
  124.079/107.175,131.052/97.934,125.525/86.846,115.057/100.212,%
  120.362/93.439}
\ipPlace{I}{151.319/83.259,144.921/91.958,138.287/100.976,158.96/91.958,%
  166.882/100.976,152.585/100.976,152.153/94.928,131.406/110.332,%
  124.263/120.044,175.1/110.332,183.631/120.044,139.105/120.044,%
  168.789/120.044,153.947/120.044,142.329/110.332,164.176/110.332,%
  153.253/110.332}
\ipPlace{J}{157.972/80.428,165.687/89.024,173.683/97.934,171.682/80.428,%
  185.392/80.428,179.642/89.024,172.333/86.124,181.976/107.175,%
  190.583/116.766,199.102/80.428,212.813/80.428,196.45/107.175,%
  207.554/89.024,202.103/97.934,186.434/100.212,194.993/86.846,%
  190.771/93.439}
\ipPlace{K}{151.071/64.294,143.752/56.285,136.682/48.547,157.207/56.285,%
  163.135/48.547,149.909/48.547,150.287/53.676,129.848/41.068,%
  123.238/33.835,168.866/41.068,174.408/33.835,136.03/33.835,%
  161.615/33.835,148.823/33.835,139.602/41.068,159.111/41.068,%
  149.357/41.068}
\ipPlace{L}{175.407/24.792,169.784/32,163.967/39.456,162.392/24.792,%
  149.378/24.792,156.548/32,162.905/29.57}
\ipPlace{M}{176.151/18.064,170.468/25.249,164.586/32.685,162.971/18.064,%
  149.791/18.064,157.061/25.249,163.497/22.826}
\ipPlace{N}{164.39/12.652}
\draw[ipDivider,line width=.6bp,dash pattern=on 2.4bp off 1.8bp]
  (11.289,77.629)--(222.394,77.629);
\foreach \p in {A,B,C,D,E,F,G,H,I,J}{
  \path[fill=white,draw=ipOutline,line join=miter,line width=.5bp]
    (\p-0)--(\p-8)--(\p-10)--cycle;}
\foreach \p in {A,C,E,F,G,H,J}{\ipSeed{\p}}
\foreach \p in {B,D,I}{\ipFull{\p}}
\foreach \p in {A,C,E,F,G,H,J}{
  \draw[ipEdge,line join=miter,line width=.5bp] (\p-0)--(\p-2)--(\p-4)--cycle;}
\foreach \p in {A,B,C,D,E,F,G,H,I,J}{
  \draw[mesh] (\p-8)--(\p-7)--(\p-2)--(\p-1)--(\p-0)
    (\p-0)--(\p-3)--(\p-4)--(\p-9)--(\p-10)
    (\p-8)--(\p-11)--(\p-13)--(\p-12)--(\p-10)
    (\p-2)--(\p-5)--(\p-4) (\p-7)--(\p-14)--(\p-16)--(\p-15)--(\p-9)
    (\p-6)--(\p-1) (\p-6)--(\p-3) (\p-6)--(\p-5)
    (\p-11)--(\p-14) (\p-13)--(\p-16) (\p-12)--(\p-15);}
\coordinate (hub) at (85.833,77.629);
\def\ipSupport{A-3,A-8,B-3,B-4,C-2,C-6,F-2,F-4,G-11,G-16}
\foreach \q in \ipSupport \draw[ipOrange,line width=.6bp] (hub)--(\q);
\foreach \q in \ipSupport \path[support ring] (\q) circle[radius=2.585bp];
\path[fill=ipOrange,draw=ipOrange,line width=.6bp] (hub) circle[radius=1.323bp];
\foreach \p in {A,C,E,F,G,H,J}{
  \foreach \j in {0,...,6}  \path[retained] (\p-\j) circle[radius=1.406bp];
  \foreach \j in {7,...,16} \path[added] (\p-\j) circle[radius=1.406bp];}
\foreach \p in {B,I}{
  \foreach \j in {0,...,16} \path[retained] (\p-\j) circle[radius=1.406bp];}
\fill[ipMist,opacity=.8] (D-8)--(D-0)--(D-10)--(M-0)--(N-0)--(M-4)--(K-8)--cycle;
\begin{scope}[fill opacity=.55]
  \ipFull{K}\ipSeed{L}\ipSeed{M}
\end{scope}
\draw[ipBulk,opacity=.6,line width=.4bp,line join=miter,dash pattern=on .6bp off .8bp]
  (K-0)--(K-8)--(K-10)--cycle (L-0)--(L-2)--(L-4)--cycle (M-0)--(M-2)--(M-4)--cycle;
\draw[ipBulk,line width=.5bp,dash pattern=on 1.5bp off 1bp]
  (D-0)--(D-10) (D-8)--(D-10) (D-0)--(D-8)
  (M-0)--(M-4) (M-0)--(N-0) (M-4)--(N-0)
  (K-0)--(M-2) (K-0)--(N-0) (M-2)--(N-0) (M-0)--(M-2)
  (K-8)--(M-4) (K-8)--(N-0) (K-0)--(K-8)
  (D-0)--(K-0) (D-10)--(M-0) (D-8)--(K-8);
\foreach \j in {0,...,16} \path[measured] (K-\j) circle[radius=1.421bp];
\foreach \p in {L,M}{\foreach \j in {0,...,6} \path[measured] (\p-\j) circle[radius=1.421bp];}
\path[measured] (N-0) circle[radius=1.421bp];
\foreach \j in {0,...,16} \path[retained] (D-\j) circle[radius=1.406bp];
\draw[boundary] (11.289,77.629)--(52.895,37.537)--(180.788,37.537)--(222.394,77.629)
  --(193.708,125.821)--(39.975,125.821)--cycle;
\node[anchor=west,align=left] at (222,57.58) {\textbf{Left block}\\[-1bp](85 data qubits)};
\node[anchor=west,align=left] at (222,100.5) {\textbf{Right block}\\[-1bp](85 data qubits)};
\node[anchor=south west,text=black] at (203.66,126.321) {$\code{170,10,17}$};
\begin{scope}[every node/.style={anchor=west,inner sep=0pt,outer sep=0pt,text=ipInk,font=\fontsize{9}{11}\selectfont}]
  \path[retained] (16,141) circle[radius=2.05bp];
  \node at (24,141) {Data qubits};
  \path[added,line width=.65bp] (82,141) circle[radius=2.05bp];
  \node at (90,141) {Added during growth};
  \path[measured,line width=.65bp,dash pattern=on 1.25bp off .9bp] (181,141) circle[radius=2.05bp];
  \node at (189,141) {Discarded after distillation};
  \path[support ring,line width=.8bp] (16,154) circle[radius=2.85bp];
  \node at (24,154) {Support of a target 2BGA stabiliser};
  \draw[boundary,line width=.8bp] (171,154)--(173.8,151.3)--(182.2,151.3)
    --(185,154)--(183.1,157.2)--(172.9,157.2)--cycle;
  \node at (189,154) {2BGA target boundary};
  \newcommand{\ipKeyPatch}{%
    \fill[ipBlue]  (-8,7)--(-4,0)--(0,2)--(0,7)--cycle;
    \fill[ipGreen] (0,7)--(0,2)--(4,0)--(8,7)--cycle;
    \fill[ipGold]  (-4,0)--(0,2)--(4,0)--(0,-7)--cycle;
    \draw[ipEdge,line width=.48bp] (-8,7)--(0,-7)--(8,7)--cycle
       (-4,0)--(0,2)--(4,0) (0,2)--(0,7);}
  \begin{scope}[shift={(21,172)}]\ipKeyPatch\end{scope}
  \node[anchor=center] at (32,172) {/};
  \begin{scope}[shift={(43,172)}]
    \fill[ipBlue]  (-8,7)--(0,-8)--(0,2)--cycle;
    \fill[ipGreen] (8,7)--(0,-8)--(0,2)--cycle;
    \fill[ipGold]  (-8,7)--(0,2)--(8,7)--cycle;
    \draw[ipEdge,line width=.5bp] (-8,7)--(0,-8)--(8,7)--cycle
      (-8,7)--(0,2)--(8,7) (0,2)--(0,-8);
  \end{scope}
  \node at (59,172) {Arbitrary initial logical state via injection or transversal gates};
  \begin{scope}[shift={(21,193)}]
    \draw[ipEdge,line width=.5bp] (-8,7)--(0,-7)--(8,7)--cycle;
    \begin{scope}[shift={(4,3.5)},scale=.5]\ipKeyPatch\end{scope}
  \end{scope}
  \node[anchor=center] at (32,193) {/};
  \begin{scope}[shift={(43,193)}]
    \fill[ipBlue,opacity=.38] (-8,7)--(0,-8)--(0,1)--cycle;
    \fill[ipGreen,opacity=.38] (8,7)--(0,-8)--(0,1)--cycle;
    \draw[ipBulk,line width=.55bp,dash pattern=on 1.5bp off 1bp]
      (-8,7)--(0,-8)--(8,7) (0,-8)--(0,1);
    \begin{scope}[shift={(0,4)},yscale=.42857]\ipKeyPatch\end{scope}
  \end{scope}
  \node at (59,193) {Logical state after growth or mapping to a 2D colour code};
\end{scope}
\end{tikzpicture}%
}
\caption{Arbitrary logical states can be prepared on different colour codes by injection or transversal gates, and their fidelity improved through verification, cultivation or distillation. Through \emph{in-place escape}, the resulting colour-code patches are encoded into a single 2BGA block by measuring its stabilisers on the same data qubits.}
\label{fig:ip-escape}
\end{figure}
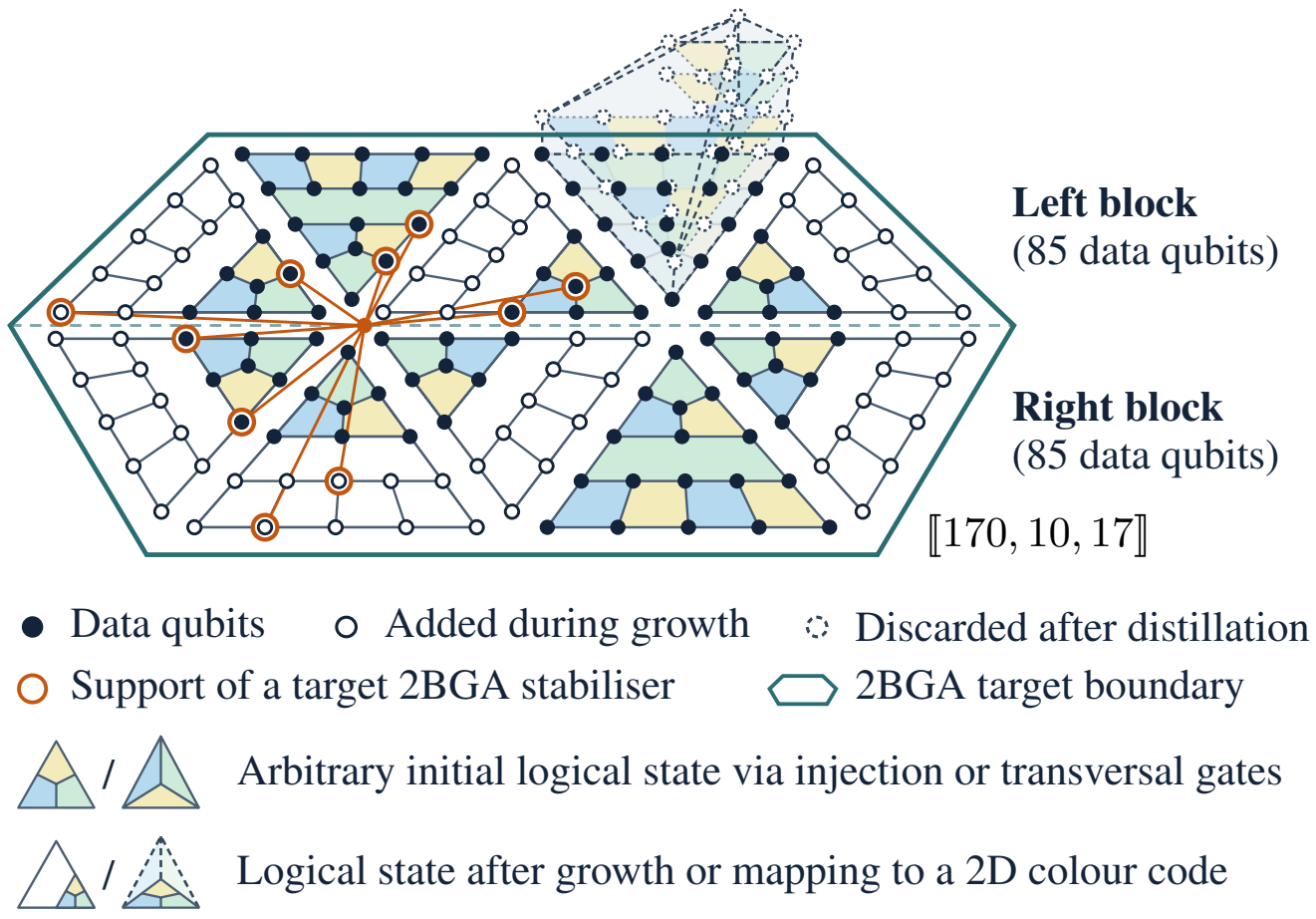

This observation suggests a more general strategy for logical state preparation. Resources can first be prepared and verified in small codes suited to the target states, before being transferred into a larger computational code. The Steane and quantum Golay codes, for example, support transversal Clifford gates that facilitate the preparation and verification of stabiliser resources, including entangled states. The efficiency of this strategy therefore depends on the availability of low-overhead escape protocols.

Of particular interest are \emph{quantum low-density parity-check} (qLDPC) codes, which can protect many logical qubits within a single block while maintaining sparse stabiliser checks and large code distance~\cite{LDPCReview,Panteleev,LeverrierLDPC,VidickLDPC,BravyiBivariateBicycle,OurPlanarArchitecture,LiangGuChen2026}. Extending these advantages to universal computation has motivated proposals for efficient computing architectures, fast logical measurements and parallel operations~\cite{Preskill10000,Huang2023HomomorphicMeasurements,xu2024fastparallelizablelogicalcomputation,QGPU,ZhouGuEisertZhao2026}.

Encoding multiple logical qubits within a single block, however, introduces an additional challenge for resource preparation. While preparing all logical qubits in $|0\rangle$ or all in $|+\rangle$ is straightforward for many \emph{Calderbank–Shor–Steane} (CSS) codes, addressable gate teleportation requires \emph{inhomogeneous} logical states. For instance, applying $T$ gates to a selected subset of logical qubits can be achieved by preparing a resource block containing $|T\rangle$ on the targeted qubits and $|+\rangle$ elsewhere. This motivates the development of methods for transferring independently prepared resources into designated logical qubits of a shared qLDPC block. General-purpose interfaces based on code surgery or logical teleportation can, however, incur substantial spacetime overhead~\cite{Vuillot2019GaugeFixing,ImprovedQLDPCSurgery,swaroop2025universaladaptersquantumldpc}. Hence, even when the memory is compact, loading the resources needed for computation can require substantial space and time.

\begin{figure}[t]
\centering
\begingroup
\definecolor{parInk}{HTML}{13233A}
\definecolor{parRusset}{RGB}{176,88,46}
\definecolor{parRussetDark}{RGB}{126,58,26}
\definecolor{parGold}{RGB}{183,166,42}
\definecolor{parGoldDark}{RGB}{125,103,22}
\definecolor{parNavy}{HTML}{33465C}
\definecolor{parNavyEdge}{HTML}{33465C}
\definecolor{parNavyErr}{RGB}{128,140,154}
\definecolor{parProxy}{RGB}{112,125,140}
\definecolor{parProxyDark}{RGB}{94,109,125}
\definecolor{parSplit}{RGB}{164,174,184}
\definecolor{parGrid}{RGB}{236,239,242}
\definecolor{parMega}{HTML}{B5DAF0}
\definecolor{parGiga}{HTML}{CDEBD9}
\providecommand{\code}[1]{\ensuremath{\llbracket #1 \rrbracket}}
\providecommand{\legTri}[2]{\tikz[baseline=-0.5ex]{\filldraw[fill=#1,draw=#2,line width=.4pt] (0,2.2pt)--(-2.15pt,-1.55pt)--(2.15pt,-1.55pt)--cycle;}}
\providecommand{\legCirc}[2]{\tikz[baseline=-0.5ex]{\filldraw[fill=#1,draw=#2,line width=.4pt] (0,0) circle (2.05pt);}}
\providecommand{\legSq}[2]{\tikz[baseline=-0.5ex]{\filldraw[fill=#1,draw=#2,line width=.4pt] (-1.85pt,-1.85pt) rectangle (1.85pt,1.85pt);}}
\providecommand{\legOpenCirc}[1]{\tikz[baseline=-0.5ex]{\filldraw[fill=white,draw=#1,line width=.65pt] (0,0) circle (2.05pt);}}
\resizebox{\columnwidth}{!}{%
\begin{tikzpicture}[
    text=black,
    plotlabel/.style={font=\fontsize{6.6}{7.8}\selectfont,inner sep=1pt,text=black},
    proxylabel/.style={plotlabel,text=black},
    ownlabel/.style={font=\fontsize{6.8}{8.0}\selectfont,inner sep=1pt},
]
\begin{axis}[
    name=mainaxis,
    scale only axis=true,
    width=6.95cm,
    height=7.45cm,
    xmode=log,ymode=log,
    xmin=480,xmax=7.5e5,
    ymin=1.6e-11,ymax=1.35e-5,
    xtick={1000,10000,100000},
    xticklabels={$10^3$,$10^4$,$10^5$},
    ytick={1e-10,1e-9,1e-8,1e-7,1e-6,1e-5},
    yticklabels={$10^{-10}$,$10^{-9}$,$10^{-8}$,$10^{-7}$,$10^{-6}$,$10^{-5}$},
    xminorticks=true,yminorticks=true,
    grid=none,ymajorgrids=true,
    major grid style={draw=parGrid,line width=.3pt},
    axis background/.style={fill=white},
    axis line style={parInk,line width=.5pt},
    tick align=inside,
    major tick length=2.6pt,minor tick length=1.3pt,
    tick style={parInk,line width=.4pt},
    xlabel={Spacetime volume (qubit$\cdot$layers / $T$)},
    ylabel={Logical error rate per $T$ output},
    xlabel style={font=\fontsize{8.2}{9.6}\selectfont,text=black,yshift=-1pt},
    ylabel style={font=\fontsize{8.2}{9.6}\selectfont,text=black,at={(axis description cs:-0.105,0.5)},anchor=south},
    tick label style={font=\fontsize{7.3}{8.5}\selectfont,text=black},
    clip marker paths=true,
]
\pgfplotsextra{%
\begin{pgfonlayer}{axis background}
\fill[parMega!18,draw=none]
    (axis cs:480,1e-9) rectangle (axis cs:7.5e5,1e-6);
\fill[parGiga!18,draw=none]
    (axis cs:480,1.6e-11) rectangle (axis cs:7.5e5,1e-9);
\end{pgfonlayer}
}

\addplot[forget plot,no marks,draw=parRusset!40,
    dash pattern=on 2.6pt off 1.8pt,line width=.55pt]
    coordinates {(932.9,1.485e-7) (18933,1.009e-10)};
\addplot[forget plot,no marks,draw=parGold!55,
    dash pattern=on 2.6pt off 1.8pt,line width=.55pt]
    coordinates {(972.8,4.849e-8) (36395,9.309e-11)};

\draw[parSplit,dash pattern=on 2.4pt off 2pt,line width=.45pt]
    (axis cs:480,1e-6)--(axis cs:7.5e5,1e-6);
\draw[parSplit,dash pattern=on 2.4pt off 2pt,line width=.45pt]
    (axis cs:480,1e-9)--(axis cs:7.5e5,1e-9);
\node[plotlabel,anchor=north east,text=black,xshift=-2pt,yshift=-1.5pt]
    at (axis cs:7.5e5,1e-6) {Megaquop};
\node[plotlabel,anchor=north east,text=black,xshift=-2pt,yshift=-1.5pt]
    at (axis cs:7.5e5,1e-9) {Gigaquop};

\addplot[forget plot, only marks, mark=*, mark size=2.05pt, mark options={draw=parProxyDark, fill=white, line width=0.65pt}]
    coordinates {(77795, 4.044e-9) (154364, 2.229e-9)};

\addplot[forget plot, only marks, mark=*, mark size=2.05pt, mark options={draw=parProxy, fill=white, line width=0.65pt}]
    coordinates {
        (14935, 1.772e-9)
        (1400, 3.1e-6)
        (1900, 6.5e-7) (2100, 4.8e-7)
        (62000, 3.2e-7)
    };

\addplot[
    forget plot, only marks, mark=*, mark size=2.05pt,
    mark options={fill=parNavy, draw=parNavyEdge, line width=0.45pt},
    error bars/.cd, y dir=both, y explicit,
        error bar style={draw=parNavyErr, line width=0.6pt},
        error mark options={draw=parNavyErr, mark size=1.55pt, line width=0.6pt},
] coordinates {
    (24651,5.91e-10) += (0,1.87e-9) -= (0,4.49e-10)
};
\addplot[forget plot, only marks, mark=*, mark size=2.05pt, mark options={fill=parNavy, draw=parNavyEdge, line width=0.45pt}]
    coordinates {(2196, 4.31e-7)};

\addplot[forget plot, only marks, mark=*, mark size=2.05pt, mark options={fill=parNavy, draw=parNavyEdge, line width=0.4pt}]
    coordinates {(13584, 8.97e-7) (6101, 1.26e-6)};

\addplot[
    forget plot, only marks, mark=*, mark size=2.05pt,
    mark options={fill=parNavy, draw=parNavyEdge, line width=0.45pt},
    error bars/.cd, y dir=both, y explicit,
        error bar style={draw=parNavyErr, line width=0.6pt},
        error mark options={draw=parNavyErr, mark size=1.55pt, line width=0.6pt},
] coordinates {
    (28000,1.10e-6) += (0,1.3e-6) -= (0,7.0e-7)
};

\addplot[
    forget plot, only marks, mark=*, mark size=2.05pt,
    mark options={fill=parNavy, draw=parNavyEdge, line width=0.45pt},
    error bars/.cd, y dir=both, y explicit,
        error bar style={draw=parNavyErr, line width=0.6pt},
        error mark options={draw=parNavyErr, mark size=1.55pt, line width=0.6pt},
] coordinates {
    (392827,1.24e-8) += (0,7.50e-9) -= (0,4.65e-9)
};
\addplot[forget plot, only marks, mark=*, mark size=2.05pt, mark options={fill=parNavy, draw=parNavyEdge, line width=0.45pt}]
    coordinates {(76486, 3.88e-6)};

\addplot[
    forget plot, only marks, mark=triangle*, mark size=2.55pt,
    mark options={fill=parRusset, draw=parRussetDark, line width=0.45pt},
    error bars/.cd, y dir=both, y explicit,
        error bar style={draw=parRussetDark, line width=0.75pt},
        error mark options={draw=parRussetDark, mark size=1.75pt, line width=0.75pt},
] coordinates {
    (18933,1.009e-10) += (0,3.411e-11) -= (0,2.730e-11)
    (932.9,1.485e-7) += (0,4.09e-8) -= (0,4.09e-8)
};

\addplot[
    forget plot, only marks, mark=square*, mark size=2.0pt,
    mark options={fill=parGold, draw=parGoldDark, line width=0.45pt},
    error bars/.cd, y dir=both, y explicit,
        error bar style={draw=parGoldDark, line width=0.75pt},
        error mark options={draw=parGoldDark, mark size=1.75pt, line width=0.75pt},
] coordinates {
    (36395,9.309e-11) += (0,4.145e-11) -= (0,3.123e-11)
    (972.8,4.849e-8) += (0,2.48e-8) -= (0,2.48e-8)
};

\tikzset{label lead/.style={draw=parNavyErr,line width=.35pt,
    shorten >=2.2pt,shorten <=1pt}}

\node[ownlabel,anchor=north,align=center,text=black]
    at (axis cs:27000,4.1e-11) {$\code{170,10,17}$ ($10T$)};
\node[ownlabel,anchor=east,text=black,xshift=-4pt]
    (oursLarge3D) at (axis cs:18933,1.009e-10) {3D};
\node[ownlabel,anchor=west,text=black,xshift=4pt]
    (oursLarge2D) at (axis cs:36395,9.309e-11) {2D};
\node[ownlabel,anchor=north,align=center,text=black]
    at (axis cs:1020,1.65e-8) {$\code{42,6,7}$\\[-.5pt]($6T$)};
\node[ownlabel,anchor=west,text=black]
    (oursSmall3D) at (axis cs:1120,1.485e-7) {3D};
\node[ownlabel,anchor=west,text=black]
    (oursSmall2D) at (axis cs:1120,4.849e-8) {2D};

\node[plotlabel,anchor=north west]
    (yuTen) at (axis cs:30000,4.2e-10) {Yu \emph{et al.}$^\dagger$ ($10T$)};
\draw[label lead] (yuTen.north west)--(axis cs:24651,5.91e-10);
\node[plotlabel,anchor=west]
    (yuSix) at (axis cs:3000,2.6e-7) {Yu \emph{et al.}$^\dagger$ ($6T$)};
\draw[label lead] (yuSix.west)--(axis cs:2196,4.31e-7);

\node[plotlabel,anchor=south west]
    (liuEight) at (axis cs:22000,7.0e-6) {Liu \emph{et al.} ($8T$)};
\draw[label lead] (liuEight.south west)--(axis cs:13584,8.97e-7);
\node[plotlabel,anchor=south]
    (liuSix) at (axis cs:6500,1.6e-6) {Liu \emph{et al.} ($6T$)};
\draw[label lead] (liuSix.south)--(axis cs:6101,1.26e-6);

\node[plotlabel,anchor=west,xshift=4.5pt,yshift=4pt]
    (leeOne) at (axis cs:28000,1.10e-6) {Lee ($1T$)};
\draw[label lead] (leeOne.west)--(axis cs:28000,1.10e-6);
\node[plotlabel,anchor=west]
    (chaseUpper) at (axis cs:90000,5.5e-6) {Chase \emph{et al.}$^\dagger$ ($1T$)};
\draw[label lead] (chaseUpper.west)--(axis cs:76486,3.88e-6);
\node[plotlabel,anchor=east,align=right]
    (chaseLower) at (axis cs:260000,2.1e-8) {Chase \emph{et al.}$^\dagger$\\($1T$)};
\draw[label lead] (chaseLower.east)--(axis cs:392827,1.24e-8);

\node[proxylabel,anchor=west]
    (gidneyOne) at (axis cs:180000,2.229e-9) {Gidney \emph{et al.}};
\draw[label lead] (gidneyOne.west)--(axis cs:154364,2.229e-9);
\node[proxylabel,anchor=west,xshift=4pt,yshift=2pt]
    (sahayOne) at (axis cs:77795,4.044e-9) {Sahay \emph{et al.}};
\draw[label lead] (sahayOne.west)--(axis cs:77795,4.044e-9);
\node[proxylabel,anchor=east,xshift=-4pt,yshift=3pt]
    (buttTwo) at (axis cs:14935,1.772e-9) {Butt \emph{et al.} ($2T$)};
\draw[label lead] (buttTwo.east)--(axis cs:14935,1.772e-9);

\draw[parProxyDark,->,line width=.5pt]
    (axis cs:62000,3.5e-7)--(axis cs:62000,6.0e-7);
\node[proxylabel,anchor=west,align=left]
    (buttThirtyFour) at (axis cs:80000,3.2e-7) {Butt \emph{et al.}\\($34T$, lower bound)};
\draw[label lead] (buttThirtyFour.west)--(axis cs:62000,3.2e-7);

\node[proxylabel,anchor=west]
    (buttSix) at (axis cs:600,7.0e-6) {Butt \emph{et al.} ($6T$)};
\draw[label lead] (buttSix.south)--(axis cs:1400,3.1e-6);
\node[proxylabel,anchor=east,align=right,font=\fontsize{6.6}{7.0}\selectfont]
    (buttSelfDualFive) at (axis cs:1450,1.5e-6) {Butt \emph{et al.}\\($5T$)};
\draw[label lead] (buttSelfDualFive.east)--(axis cs:1900,6.5e-7);
\node[proxylabel,anchor=east,align=right,font=\fontsize{6.6}{7.0}\selectfont]
    (buttSelfDualThree) at (axis cs:1450,3.5e-7) {Butt \emph{et al.}\\($3T$)};
\draw[label lead] (buttSelfDualThree.east)--(axis cs:2100,4.8e-7);

\end{axis}

\node[anchor=south west,inner sep=0pt,yshift=5pt,text=black,
    font=\fontsize{6.7}{8.2}\selectfont] at (mainaxis.north west) {%
\begin{tabular*}{6.95cm}{@{}l@{\extracolsep{\fill}}l@{}}
\legTri{parRusset}{parRussetDark}~3D-to-2BGA prep and escape
&
\legSq{parGold}{parGoldDark}~2D cultivation and escape
\\[2pt]
\legCirc{parNavy}{parNavyEdge}~Non-Clifford simulations
&
\legOpenCirc{parProxy}~Idle-free Clifford proxy
\end{tabular*}%
};
\end{tikzpicture}%
}
\endgroup
\caption{Filled symbols denote exact non-Clifford $|T\rangle$ simulations with idling errors: rust triangles and yellow squares show our end-to-end 3D and 2D schemes under uniform circuit-level depolarising noise, with 95\% confidence intervals, while slate circles show benchmarks from Yu \emph{et al.}~\cite{Yu2026MagicStateCultivation}, Liu \emph{et al.}~\cite{Liu2026ParallelEscape}, Lee~\cite{Lee2026QuotientCultivation} (modified three-qubit-gate noise), and Chase and Labib~\cite{Chase2026Clifft} (closed-boundary state infidelity). Open symbols show idle-free Clifford-proxy results from Butt \emph{et al.}~\cite{Butt2026ParallelEmbedding}, including their re-simulations of Sahay \emph{et al.}~\cite{Sahay2026FoldTransversal} and Gidney \emph{et al.}~\cite{Gidney2024Cultivation}, which include consumption and subsequent memory errors. The upward arrow marks the estimated $34T$ error lower bound, $\dagger$ denotes converted spacetime estimates, and tags (e.g., $10T$) give the number of logical $|T\rangle$ states produced per block.
}
\label{fig:simulation-results}
\end{figure}
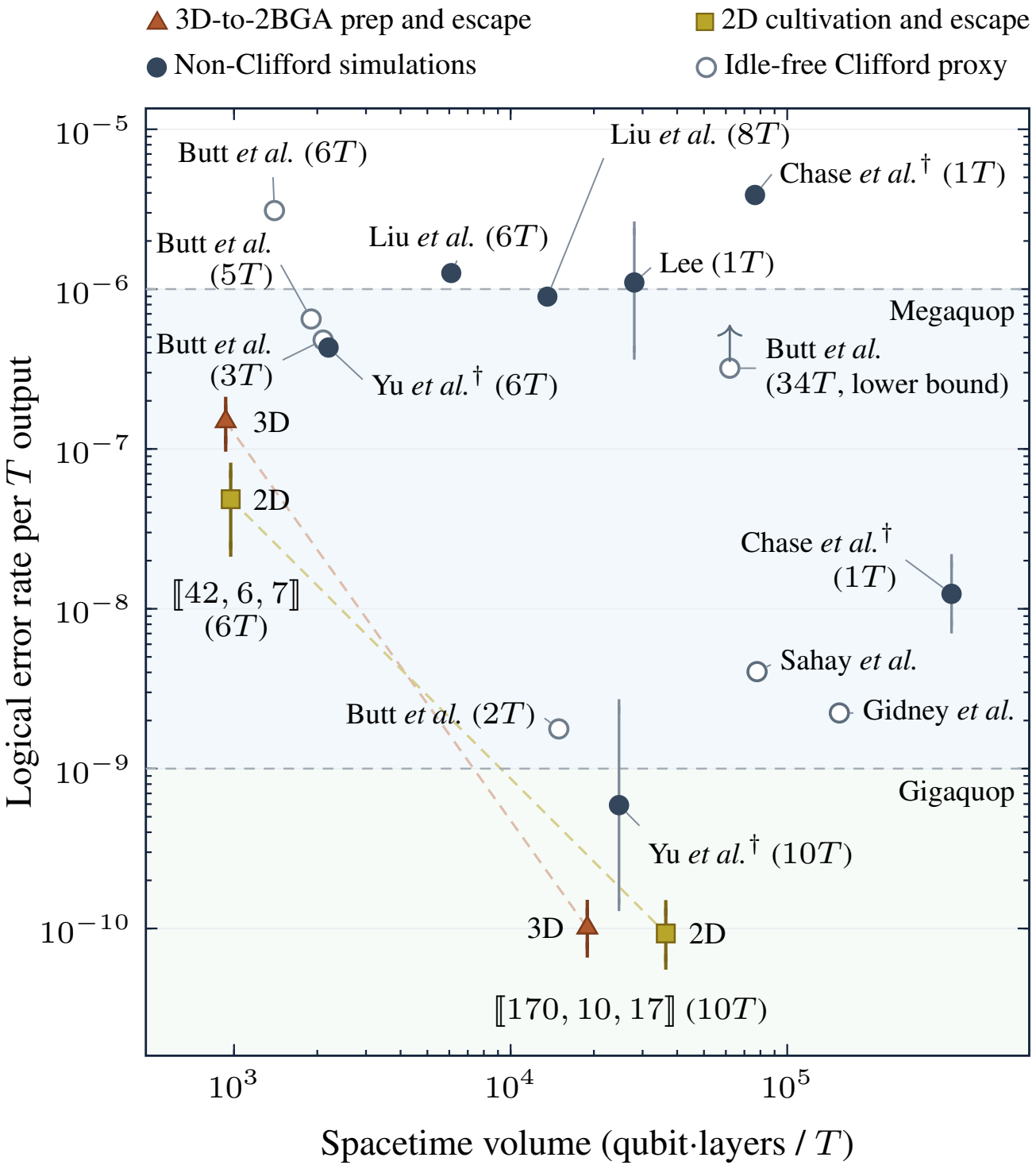

In this Letter, we resolve this tension by designing qLDPC codes that admit \emph{in-place escape} from collections of small codes: logical resources prepared by different methods are transferred into a shared high-rate block by measuring new stabilisers on the same data qubits (see Fig.~\ref{fig:ip-escape}). We formulate algebraic design criteria that ensure the preservation of arbitrary logical states, including entanglement, during escape, while maintaining the code distance of the initial patches against physical errors under ideal stabiliser measurements. These criteria guide the construction of Abelian and non-Abelian \emph{two-block group-algebra} (2BGA) codes that admit in-place escape from colour code or quantum Golay code patches. For preparing magic states on the colour code patches, we consider two routes: cultivation in 2D colour codes, and preparation using transversal $T$ gates in 3D colour codes. We benchmark
$|T\rangle$-state cultivation followed by five-round in-place escape into the $\code{170,10,17}$ target using exact non-Clifford simulations under uniform circuit-level depolarising noise with idling errors at $p=10^{-3}$. The 3D and 2D routes yield estimated logical error rates of $1.01\times10^{-10}$ and $9.31\times10^{-11}$ per logical $|T\rangle$ state, with corresponding spacetime volumes of $18{,}933$ and $36{,}395$ qubit$\cdot$layers per state (Fig.~\ref{fig:simulation-results}).

\paragraph{Logical-state preparation and universal gates.}
Consider $k$ disjoint patches, each encoding one logical qubit. The tensor product of their codes immediately before escape defines the \emph{root code} on $n$ data qubits, while the logical state encoded across them may be arbitrary. In-place escape measures the stabilisers of a \emph{target code} encoding $k$ logical qubits on the same $n$ data qubits.

Selected patches can then be entangled, for example by a transversal CNOT between identical CSS patches. For suitable three-dimensional colour codes, bulk $X$ measurements can transfer the state to a 2D colour code on one face of the 3D patch, up to known Pauli corrections~\cite{bombin2016dimensional}. Since these measurements commute with target checks on the face, they can be combined in a \textit{one-step 3D-to-2BGA escape}, with details illustrated in \textit{End Matter} (EM~\ref{em:state-preparation}).

Under the reversibility condition derived below, in-place escape preserves the logical state up to known Pauli corrections. In our 2BGA construction, this condition is satisfied when the root codes admit logical $X$ and $Z$ representatives supported on all their qubits, and the target stabilisers commute with these representatives. The logical operators $X_i$ and $Z_i$ of each patch then remain logical operators of the target 2BGA code. Together, they form the so-called \textit{clustered logical basis} of the 2BGA code~\cite{QGPU,xu2025batchedhighrate,ismail2026fastparallelstar,Menon2026SingleShotFactories}.

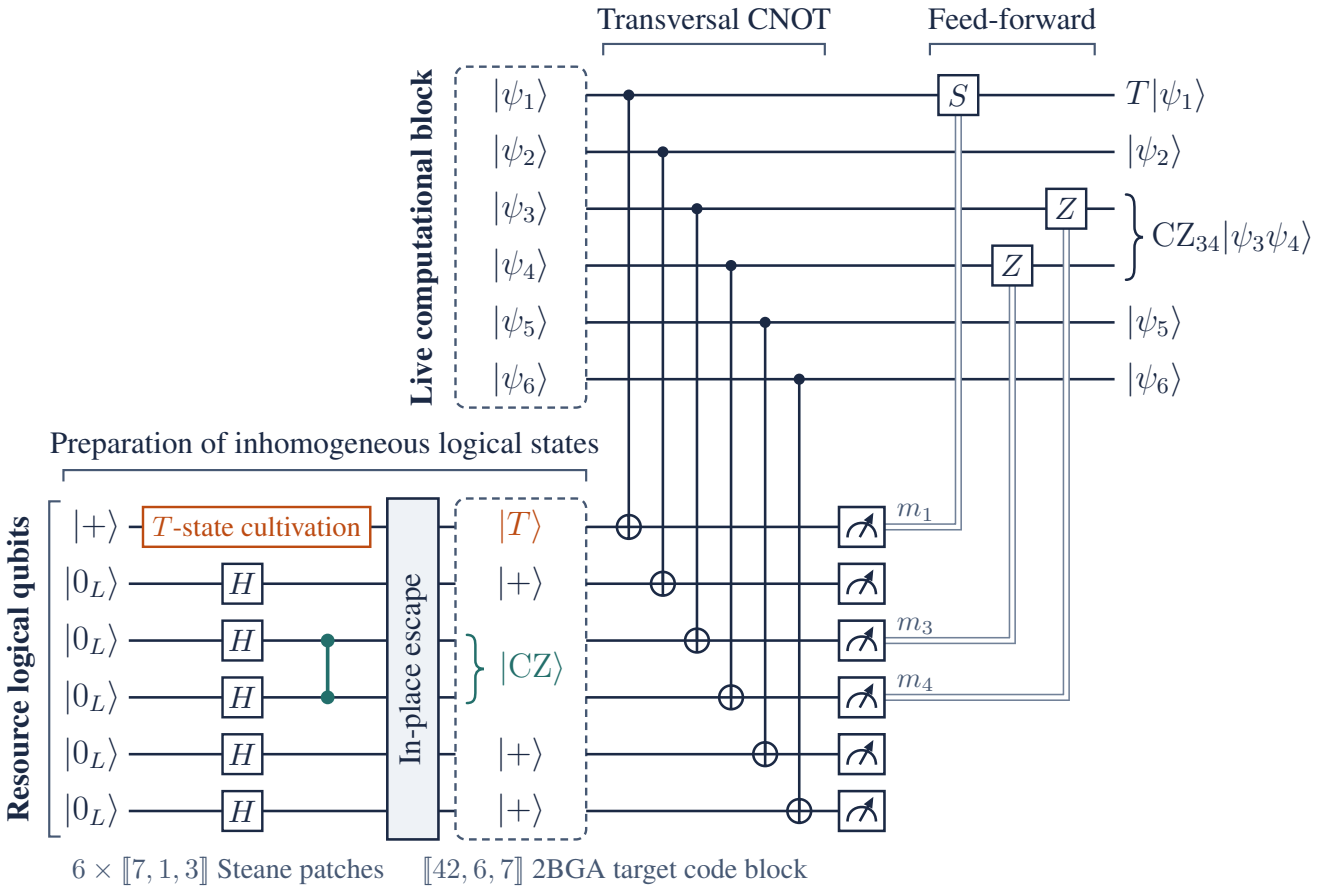
\begin{figure}[tbp]
\centering
\definecolor{injInk}{HTML}{1B2944}
\definecolor{injLabel}{HTML}{465873}
\definecolor{injReadout}{HTML}{718198}
\definecolor{injPale}{HTML}{EEF2F6}
\definecolor{injMagic}{HTML}{BD4B12}
\definecolor{injPair}{HTML}{236F6B}
\def\injket#1{\lvert #1\rangle}
\def\injbrace#1#2#3#4{%
  \begin{scope}[shift={(#1,#2)},yscale=#3]
    \draw[draw=#4,line width=.88bp,line cap=round]
      (0,-1) .. controls (3,-1) and (3,-.82) .. (3,-.64)
      -- (3,-.25) .. controls (3,-.08) and (4.25,0) .. (6,0)
      .. controls (4.25,0) and (3,.08) .. (3,.25) -- (3,.64)
      .. controls (3,.82) and (3,1) .. (0,1);
  \end{scope}}
\resizebox{\columnwidth}{!}{%
\begin{tikzpicture}[x=1bp,y=-1bp,inner sep=0pt,outer sep=0pt,
  text=injInk,font=\fontsize{12}{13}\selectfont,
  wire/.style={draw=injInk,line width=.91bp},
  bracket/.style={draw=injLabel,line width=.76bp},
  header/.style={font=\fontsize{10.95}{12}\selectfont},
  side/.style={header,rotate=90,font=\bfseries\fontsize{10.95}{12}\selectfont},
  note/.style={text=injLabel,font=\fontsize{10}{11}\selectfont},
  codeblock/.style={draw=injLabel,rounded corners=3.6bp,
                     line width=.84bp,dash pattern=on 2.7bp off 1.9bp},
  gate/.style={draw=injInk,fill=white,line width=.86bp,
               minimum width=14bp,minimum height=14bp,
               font=\fontsize{10.95}{12}\selectfont},
  signal/.style={draw=injReadout,line width=.55bp,double=white,
                 double distance=1.45bp,line join=miter}]
\node[header] at (109,152.5) {Preparation of inhomogeneous logical states};
\draw[bracket] (17,165) -- (17,161) -- (201,161) -- (201,165);
\node[side] at (2,231) {Resource logical qubits};
\draw[bracket] (16,172) -- (12,172) -- (12,290) -- (16,290);
\foreach \y in {181,201,221,241,261,281}
  \draw[wire] (40,\y) -- (155,\y);
\node[anchor=east] at (37,181) {$\injket{+}$};
\node[gate,draw=injMagic,text=injMagic,minimum width=80bp,font=\fontsize{10}{11}\selectfont] at (85,181)
  {$T$-state cultivation};
\foreach \y in {201,221,241,261,281}{
  \node[anchor=east] at (37,\y) {$\injket{0_L}$};
  \node[gate] at (80,\y) {$H$};
}
\draw[draw=injPair,line width=1.28bp] (110,221) -- (110,241);
\foreach \y in {221,241} \fill[injPair] (110,\y) circle[radius=2.43bp];
\draw[wire,fill=injPale] (131,171) rectangle (149,291);
\node[rotate=90,header] at (140,231) {In-place escape};
\node[note] at (75,302) {$6\times\code{7,1,3}$ Steane patches};
\node[side] at (144,79) {Live computational block};
\draw[codeblock] (155,19) rectangle (201,139);
\draw[codeblock] (155,171) rectangle (201,291);
\node[text=injMagic] at (178,181) {$\injket{T}$};
\foreach \y in {201,261,281} \node at (178,\y) {$\injket{+}$};
\injbrace{159}{231}{12}{injPair}
\node[text=injPair] at (182,231) {$\injket{\mathrm{CZ}}$};
\node[note,anchor=west] at (143,302) {$\code{42,6,7}$ 2BGA target code block};
\node[header] at (246,2) {Transversal CNOT};
\draw[bracket] (207,15) -- (207,11) -- (285,11) -- (285,15);
\node[header] at (351,2) {Feed-forward};
\draw[bracket] (322,15) -- (322,11) -- (380,11) -- (380,15);
\foreach \j in {1,...,6}{
  \pgfmathsetmacro{\dataY}{29+20*(\j-1)}
  \pgfmathsetmacro{\auxY}{\dataY+152}
  \pgfmathsetmacro{\gateX}{216+12*(\j-1)}
  \node at (178,\dataY) {$\injket{\psi_{\j}}$};
  \draw[wire] (201,\dataY) -- (387,\dataY);
  \draw[wire] (201,\auxY) -- (298,\auxY);
  \draw[wire] (\gateX,\dataY) -- (\gateX,\auxY);
  \fill[injInk] (\gateX,\dataY) circle[radius=1.96bp];
  \draw[wire] (\gateX,\auxY) circle[radius=4.18bp]
    (\gateX,{\auxY-4.18}) -- (\gateX,{\auxY+4.18});
}
\foreach \j/\cx/\cy in {1/332/29,3/351/89,4/370/69}{
  \pgfmathsetmacro{\my}{181+20*(\j-1)}
  \draw[signal] (298,\my) -- (\cx,\my) -- (\cx,\cy);
  \node[note,above=2.2bp] at (317,\my) {$m_{\j}$};
}
\foreach \y in {181,201,221,241,261,281}{
  \begin{scope}[shift={(298,\y)}]
    \draw[wire,fill=white] (-8,-7) rectangle (8,7);
    \draw[wire] (-5,3.7) .. controls (-5,-3.1) and (5,-3.1) .. (5,3.7);
    \draw[wire] (-.7,3.6) -- (3.35,-3.65);
    \fill[injInk] (4.1,-5) -- (.7,-2.4) -- (3.7,-.8) -- cycle;
  \end{scope}
}
\node[gate] at (332,29) {$S$};
\node[gate] at (351,89) {$Z$};
\node[gate] at (370,69) {$Z$};
\node[anchor=west] at (391,29) {$T\injket{\psi_1}$};
\foreach \j in {2,5,6}
  \node[anchor=west] at (391,{29+20*(\j-1)}) {$\injket{\psi_{\j}}$};
\injbrace{391}{79}{15}{injInk}
\node[anchor=west] at (400,79) {$\mathrm{CZ}_{34}\injket{\psi_3\psi_4}$};
\end{tikzpicture}%
}
\caption{Simultaneous logical $T$ and $\mathrm{CZ}$ injection in a non-Abelian $\code{42,6,7}$ 2BGA code over $C_7\rtimes C_3$. A transversal $\mathrm{CZ}$ entangles Steane patches 3 and 4 before in-place escape. A single transversal CNOT couples the live computational block to the resource block. For logical $Z$ outcomes $m_i$ on the resource block, applying $S_1^{m_1}Z_4^{m_3}Z_3^{m_4}$ gives the net logical operation $T_1\mathrm{CZ}_{34}$.}
\label{fig:t-cz-injection}
\end{figure}

After in-place escape, the resource block is encoded in the same CSS code and logical basis as the computational block, allowing standard gate teleportation. To implement a diagonal logical gate $U$, we prepare the resource state $U|+\rangle^{\otimes k}$ on the initial patches and escape into the target code. The gate is then implemented through a transversal CNOT from the computational block to the resource block, followed by logical $Z$ readout and outcome-dependent corrections. In particular, addressable layers of $T$, $S$ and CZ gates can be implemented by preparing suitable product and entangled resource states on the patches, as illustrated in Fig.~\ref{fig:t-cz-injection}. The conditional $S$ corrections arising from $T$-gate injection can themselves be implemented in parallel through a second teleportation step, using a patch prepared in the $|Y\rangle$ state.

\begin{figure}[!t]
\centering
\definecolor{hadInk}{HTML}{1B2944}
\definecolor{hadLabel}{HTML}{465873}
\definecolor{hadReadout}{HTML}{718198}
\definecolor{hadState}{HTML}{236F6B}
\def\hadket#1{\lvert #1\rangle}
\resizebox{\columnwidth}{!}{%
\begin{tikzpicture}[x=1bp,y=-1bp,inner sep=0pt,outer sep=0pt,
  text=hadInk,font=\fontsize{12}{13}\selectfont,
  wire/.style={draw=hadInk,line width=.91bp},
  bracket/.style={draw=hadLabel,line width=.76bp},
  header/.style={font=\fontsize{10.95}{12}\selectfont},
  side/.style={rotate=90,align=center,font=\bfseries\fontsize{10.95}{11}\selectfont},
  note/.style={text=hadLabel,font=\fontsize{10}{11}\selectfont},
  codeblock/.style={draw=hadLabel,rounded corners=3.6bp,
                     line width=.84bp,dash pattern=on 2.7bp off 1.9bp},
  gate/.style={draw=hadInk,fill=white,line width=.86bp,
               minimum width=14bp,minimum height=14bp,
               font=\fontsize{10.95}{12}\selectfont},
  signal/.style={draw=hadReadout,line width=.55bp,double=white,
                 double distance=1.45bp,line join=miter}]
\def\hadControl#1#2{\fill[hadInk] (#1,#2) circle[radius=1.96bp];}
\def\hadTarget#1#2{%
  \draw[wire] (#1,#2) circle[radius=4.18bp]
    (#1,{#2-4.18}) -- (#1,{#2+4.18});}
\def\hadMeter#1#2{%
  \begin{scope}[shift={(110,#1)}]
    \draw[wire,fill=white] (-13,-7) rectangle (13,7);
    \draw[wire] (-10,3.7) .. controls (-10,-3.1) and (0,-3.1) .. (0,3.7);
    \draw[wire] (-5.7,3.6) -- (-1.65,-3.65);
    \fill[hadInk] (-.9,-5) -- (-4.3,-2.4) -- (-1.3,-.8) -- cycle;
    \node[header] at (6.2,0) {$#2$};
  \end{scope}}
\node[side] at (7,39) {Live\\block};
\node[side] at (7,97) {Resource\\block};
\draw[codeblock] (24,19) rectangle (62,59);
\foreach \j/\y in {1/29,2/49}{
  \node at (43,\y) {$\hadket{\psi_{\j}}$};
  \draw[wire] (62,\y) -- (407,\y);
}
\node[anchor=west] at (411,29) {$H\hadket{\psi_1}$};
\node[anchor=west] at (411,49) {$\hadket{\psi_2}$};
\def\hadLayer#1#2#3#4#5#6#7#8{%
  \begin{scope}[shift={(#1,0)}]
    \node[header] at (84.5,2) {$#2$};
    \draw[bracket] (24,15) -- (24,11) -- (145,11) -- (145,15);
    \draw[codeblock] (24,77) rectangle (62,117);
    \node[text=hadState] at (43,87) {$\hadket{#3}$};
    \node at (43,107) {$\hadket{#4}$};
    \foreach \y in {87,107} \draw[wire] (62,\y) -- (110,\y);
    \draw[wire] (77,29) -- (77,87) (89,49) -- (89,107);
    \ifnum#8=1\relax
      \hadTarget{77}{29}\hadTarget{89}{49}
      \hadControl{77}{87}\hadControl{89}{107}
    \else
      \hadControl{77}{29}\hadControl{89}{49}
      \hadTarget{77}{87}\hadTarget{89}{107}
    \fi
    \draw[signal] (110,87) -- (138,87) -- (138,29);
    \node[note,above=2.2bp] at (130,87) {$#6$};
    \hadMeter{87}{#5}\hadMeter{107}{#5}
    \node[gate] at (138,29) {$#7$};
  \end{scope}}
\hadLayer{0}{S}{Y}{+}{Z}{r}{Z}{0}
\hadLayer{127}{R_X(\pi/2)}{{-}i}{0}{X}{s}{X}{1}
\hadLayer{254}{S}{Y}{+}{Z}{t}{Z}{0}
\end{tikzpicture}%
}
\caption{Addressable logical Hadamard for $k=2$. Three fresh resource blocks implement $H_1=S_1R_{X_1}(\pi/2)S_1$ while leaving logical qubit 2 unchanged. The middle layer reverses the transversal CNOT and uses $X$ readout. For outcomes $r,s,t$ on the first resource qubit of each block, the indicated corrections can be combined into a single Pauli frame update $X_1^{r\oplus s}Z_1^{s\oplus t}$.}
\label{fig:addressable-h}
\end{figure}
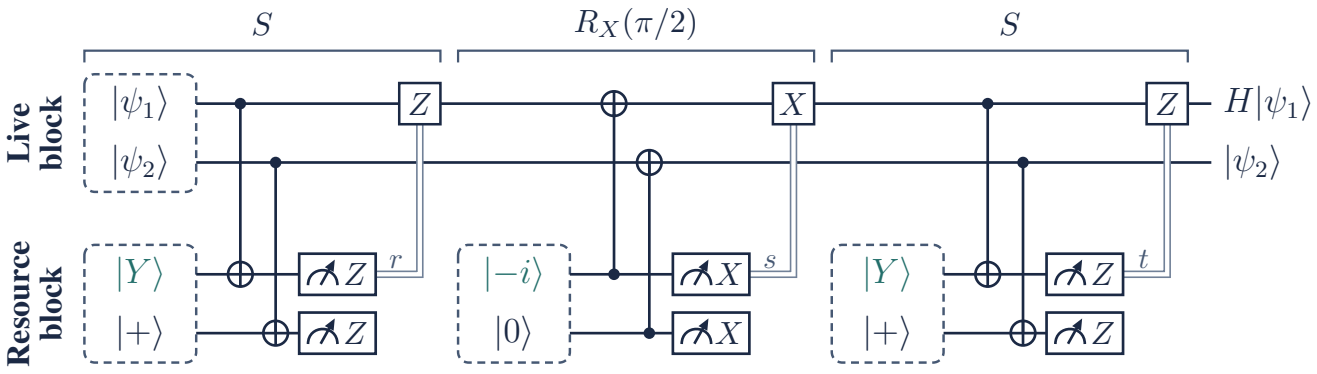

To complete the universal gate set, we also need addressable Hadamard gates. We use the following decomposition \cite{chamberland2022building, shor1997faulttolerant}:
\[
 H=S R_X(\pi/2) S,\qquad R_X(\pi/2)=\frac{I-iX}{\sqrt2}.
\]
The two $S$ layers require $|Y\rangle$ on selected resource qubits and $|+\rangle$ elsewhere. The middle layer uses $|{-}i\rangle=S^\dagger|+\rangle$ on selected qubits and $|0\rangle$ elsewhere, reverses the CNOT direction and measures the resource in the logical $X$ basis. Thus three fresh resource blocks in stabiliser states and three transversal CNOT layers suffice to apply $H$ to any chosen subset, with measurement tracked in a Pauli frame update (Fig.~\ref{fig:addressable-h}).

\paragraph{Reversibility and escape distance.}
Let $\mathcal{S},\mathcal{T}\subset\mathbb{F}_2^{2n}$ denote the root and target stabiliser spaces, both of dimension $n-k$, with compatible signs on their shared stabilisers $\mathcal{I}=\mathcal{S}\cap\mathcal{T}$. Measuring the target stabilisers preserves all logical information if and only if~\cite{LeeYoshida2026MonitoredCodes,Aasen2023MeasurementQCA}
\begin{equation}
 \mathcal{T}\cap\mathcal{S}^\perp = \mathcal{I}.
 \label{eq:ip-reversible}
\end{equation}
Here $\perp$ denotes symplectic orthogonality. This condition excludes any product of target checks that acts as a non-trivial logical operator of the root code. Corrections chosen from $\mathcal{S}$ can restore the target stabiliser signs while leaving all shared logical operators in $(\mathcal{S}+\mathcal{T})^\perp/\mathcal{I}$ unchanged.
In the clustered basis described above, the ideal switch therefore preserves the logical state.
For CSS codes, the criterion reduces to two binary cross-rank tests given in EM~\ref{em:escape-reversibility}.

Protection against incoming data errors imposes a separate requirement. Consider a data-qubit Pauli error $e$ occurring after the last trusted root check and before the ideal target measurements. Only the shared stabilisers $\mathcal{I}$ have predictable outcomes, whereas the remaining outcomes are intrinsically random. An undetected error therefore lies in $\mathcal{I}^\perp$, and it is logically harmless precisely when it lies in the gauge space $\mathcal{S}+\mathcal{T}$.
The ideal escape distance is consequently~\cite{Vuillot2019GaugeFixing}
\begin{equation}
 d_{\mathrm{escape}} = \min_{e \in \mathcal{I}^\perp \setminus (\mathcal{S}+\mathcal{T})} \mathrm{wt}(e) \le \min(d_{\mathcal{S}}, d_{\mathcal{T}}).
 \label{eq:ip-descape}
\end{equation}
Here $d_{\mathcal{S}}=d_{\mathrm{root}}$ and $d_{\mathcal{T}}$ are the root and target distances, respectively. Our goal is $d_{\mathrm{escape}}=d_{\mathrm{root}}$, which depends on the overlap of the two stabiliser spaces and hence on both the target code and the within-patch qubit placement.

\paragraph{Designing compatible Abelian and non-Abelian 2BGA targets.}
A 2BGA code~\cite{LinPryadko2024,WangLinPryadko2023} has two data blocks, each indexed by a finite group $G$, and is specified by seeds $a,b$ in the group algebra $\mathbb F_2[G]$. The checks indexed by $g\in G$ have supports $(ag,gb)$ for $X$ and $(gb^*,a^*g)$ for $Z$, where $*$ extends group inversion linearly. Stacking $ag$
and $gb$ as the rows of $A$ and $B$, respectively, gives the target parity-check matrices
\begin{equation}
 H_X=\bigl[A\;B\bigr],\qquad
 H_Z=\bigl[B^{\mathsf T}\;A^{\mathsf T}\bigr].
 \label{eq:ip-main-ordered}
\end{equation}
All checks have weight $w=\mathrm{wt}(a)+\mathrm{wt}(b)$. Left and right multiplication commute, so $H_XH_Z^{\mathsf T}=AB+BA=0$ even when $G$ is non-Abelian.

For the Abelian family $G=C_m\times C_M$ being the product of cyclic groups with $m$ odd, label qubits by $x^iy^j$ and place one $\code{m,1,d_{\mathrm{root}}}$ CSS root with whole-patch logical $X$ and $Z$ on each fibre of fixed $j$.
Each fibre corresponds to one root patch, and the $x$-coordinates specify the support of its stabilisers on the data qubits.
We hence require both seeds to have even weight on every fibre,
\begin{equation}
 a(1,y)=b(1,y)=0\quad\text{in }\mathbb F_2[y]/(y^M-1).
 \label{eq:ip-fibre-parity}
\end{equation}

More generally, we can label the patches in each block by the elements of any finite group $Q$ of order $M$ and take $G=C_m\rtimes_\phi Q$. Here $\phi:Q\to\operatorname{Aut}(C_m)$ describes the action of $Q$ on the within-patch coordinate. This construction also accommodates non-Abelian groups of patch labels \(Q\), including direct products such as \(C_m\times S_3\).

The patches in each block are indexed by the quotient group $G/C_m\cong Q$, with each patch supported on the corresponding coset of $C_m$. The fibre-parity condition in Eq.~\eqref{eq:ip-fibre-parity} becomes
\begin{equation}
 \pi(a)=\pi(b)=0,\qquad \pi:\mathbb F_2[G]\to\mathbb F_2[Q],
 \label{eq:ip-coset-parity}
\end{equation}
where $\pi$ sums the coefficients on each coset. Left and right translations and inversion permute the cosets, so every target check has even overlap with every patch. The whole-patch $X$ and $Z$ operators thus commute with the target checks and anticommute on each patch because $m$ is odd. When the target check ranks give $k_{\mathrm{target}}=2M$, these pairs form a complete shared logical basis and escape is reversible.

To compute the escape distance, we seek the lowest-weight incoming Pauli error that commutes with every shared stabiliser in $\mathcal I$ and lies outside $\mathcal S+\mathcal T$. Such an error can have a nonzero root syndrome. We group these errors by their root syndrome because fixing it fixes the syndrome on each patch, allowing us to minimise the error weight patch by patch.
Let us first characterise the root syndrome precisely. Let $H_{\mathcal S,P}$ and $H_{\mathcal T,P}$ denote the $P$-type check matrices of the root and target codes, respectively, for $P\in\{X,Z\}$. Since the root patches are disjoint, $H_{\mathcal S,P}=\bigoplus_i H_{i,P}$, where $H_{i,P}$ is the corresponding check matrix of patch $i$. Under the reversibility condition, every undetected error has the same root syndrome as a product of target stabilisers (see EM~\ref{em:escape-reversibility}). The root syndromes of undetected errors of type $P$ therefore form the binary linear space
\begin{equation}
    \mathcal C_P=\operatorname{im}_{\mathbb F_2}
    \left(H_{\mathcal S,\bar P}H_{\mathcal T,P}^{T}\right),
  \label{eq:ip-syndrome-image}
\end{equation}
where $\bar P$ denotes the opposite Pauli type. Each column of the matrix product is the root syndrome of a $P$-type target stabiliser. For $c=(c_1,\ldots,c_{2M})\in\mathcal C_P$, let $w_i$ be the minimum weight of a $P$ error on patch $i$ with syndrome $c_i$, and $\nu_i$ the minimum odd weight of such an error. The minimum total weight is $W(c)=\sum_i w_i$.

Since the conjugate logical operators have whole-patch support, an undetected $P$ error is harmful precisely when it has odd weight on at least one patch. Imposing odd parity on patch $i$ adds $\nu_i-w_i$ to $W(c)$.
Minimising over patches, syndromes and Pauli sectors therefore gives
\begin{equation}
 d_{\mathrm{escape}}=\min_{P\in\{X,Z\}}\min_{c\in\mathcal C_P}
 \bigl[W(c)+\min_i(\nu_i-w_i)\bigr].
 \label{eq:ip-patch-distance}
\end{equation}
The zero syndrome gives $d_{\mathrm{root}}$. To establish equality, it is therefore enough to check the nonzero syndromes for which $\sum_j w_j(c_j)<d_{\mathrm{root}}$.
For $\code{17,1,5}$ colour code roots, $d_{\mathrm{escape}}=5$ if and only if every nonzero $c$ with $W(c)<5$ in either sector has local minimum weights $(2,2)$, omitting zeros. For $\code{23,1,7}$ Golay roots, the corresponding condition for $d_{\mathrm{escape}}=7$ is that every nonzero $c$ with $W(c)<7$ has local minimum weights $(2,2)$ or $(2,2,2)$ in either sector.
Further examples are given in EM~\ref{em:code-instances}.

\paragraph{Circuit-level performance.}
To benchmark end-to-end performance under uniform circuit-level depolarising noise with idling errors (SD6) at $p = 10^{-3}$, we simulate exact non-Clifford $|T\rangle$-state preparation followed by in-place escape into the $\code{42,6,7}$ (three rounds) and $\code{170,10,17}$ (five rounds) targets (Fig.~\ref{fig:simulation-results} and Table~\ref{tab:simulation-routes} in EM~\ref{em:simulation-methods}). For $\code{42,6,7}$, the 3D and 2D routes reach per-$|T\rangle$ logical error rates of $1.49\times 10^{-7}$ ($933$ qubit$\cdot$layers per $|T\rangle$) and $4.85\times 10^{-8}$ ($973$ qubit$\cdot$layers), respectively. For $\code{170,10,17}$, across up to $4.51\times 10^{11}$ $|T\rangle$ states, the corresponding 3D and 2D routes achieve $1.01\times 10^{-10}$ ($18{,}933$ qubit$\cdot$layers) and $9.31\times 10^{-11}$ ($36{,}395$ qubit$\cdot$layers). These plotted values use closed-boundary postselection and open counterparts without terminal postselection are listed in Table~\ref{tab:simulation-routes}.

\paragraph{From in-place escape to homomorphic teleportation.}
For CSS codes, the same stabiliser pairing that determines reversibility also specifies a circuit for teleporting the root state into a separate target block. A \emph{homomorphic CNOT} couples CSS codes through a network of physical CNOTs that preserves their joint stabiliser group~\cite{Huang2023HomomorphicMeasurements,xu2024fastparallelizablelogicalcomputation,benhemou2026automated}. We choose the induced logical action to couple corresponding logical qubits of the root and target. With the target initialised in $|0\rangle_L^{\otimes k}$, applying this root-to-target coupling and then measuring the root in the $X$ basis transfers the logical state up to outcome-dependent logical $Z$ corrections. We refer to this transfer as \emph{homomorphic teleportation}.

Identify the $n$ qubits of each block according to the escape placement. Let $F_{ji}=1$ denote a CNOT from root qubit $i$ to target qubit $j$. A homomorphic coupling maps root $X$ stabilisers to target $X$ stabilisers under $F$ and target $Z$ stabilisers to root $Z$ stabilisers under $F^{\mathsf T}$. For the equivalence with in-place escape, we further require each propagated support to agree with its original support up to a stabiliser of the block it came from. Writing $\Delta=F-\mathrm{Id}_n$, this means
\begin{equation}
 \operatorname{im}\Delta\subseteq\mathcal S_X,\qquad
 \operatorname{im}\Delta^{\mathsf T}\subseteq\mathcal T_Z.
 \label{eq:ip-hom-compat}
\end{equation}
Escape is reversible if and only if there exists a homomorphic CNOT of logical rank $k$ satisfying Eq.~\eqref{eq:ip-hom-compat}. To construct it, extend bases of the shared checks $\mathcal{I}_X$ and $\mathcal{I}_Z$ to bases of $\mathcal S_X$ and $\mathcal T_Z$, respectively. Write the added vectors as columns of $U$ and $V$. Equation~\eqref{eq:ip-reversible} makes $V^{\mathsf T}U$ invertible and gives the coupling
\begin{equation}
 F=\mathrm{Id}_n+U(V^{\mathsf T}U)^{-1}V^{\mathsf T}.
 \label{eq:ip-homomorphic}
\end{equation}

Both protocols detect exactly the same incoming $X$ errors. Such errors leave the root $X$ readout unchanged, and the target $Z$ checks probe precisely $F^{\mathsf T}\mathcal T_Z=\mathcal{I}_Z$. An undetected error acts identically on the logical state in either protocol. In a bare CNOT circuit, a single fault at the first gate of each affected control can reproduce this error. The circuit fault distance is therefore at most $d_{\mathrm{escape},X}$, the minimum in Eq.~\eqref{eq:ip-descape} restricted to $X$ errors. Exchanging $X$ and $Z$ in the construction and reversing the CNOT direction gives the dual bound $d_{\mathrm{escape},Z}$. For the placements in Table~\ref{tab:escape-code-instances}, both minima equal $d_{\mathrm{root}}$. In-place escape and either teleportation circuit then share the upper bound $d_{\mathrm{fault}}\le d_{\mathrm{escape}}=d_{\mathrm{root}}$ under the assumptions in EM~\ref{em:homomorphic-teleportation}.

\paragraph{Discussion.}
In-place escape provides a way to make logical-state preparation part of qLDPC code design. Different magic and stabiliser resources can be prepared on small patches, entangled as required, and assembled into a common resource block. Under the reversibility condition, ideal escape preserves this logical information on the same data qubits, while the inherited logical basis keeps the correspondence between patches and target logical qubits explicit. The resulting resource state specifies logical operations implemented through transversal coupling and readout. This connects the flexibility of small-code preparation to addressable universal gates on a separate computational block.

The escape-distance criterion makes protection during transfer an explicit design constraint. Our Abelian and non-Abelian examples retain the full root distance under ideal escape. For the studied $\code{170,10,17}$ protocols, non-Clifford simulations yield estimated errors near $10^{-10}$ per $|T\rangle$ output at $p=10^{-3}$, including noisy measurements and idling errors.

A next step is to evaluate and optimise the complete cycle from resource preparation to repeated logical gates. It remains open whether the translational symmetry of 2BGA codes can be used to certify circuit-level distance from the ideal escape distance. The relation to compatible homomorphic teleportation provides a common starting point for comparing transfer protocols under hardware constraints. Extending the simulations to inhomogeneous and entangled resources, transversal coupling and conditional corrections would determine the corresponding cost and reliability for universal computation.

\paragraph{Acknowledgements.}
We thank Stergios Koutsioumpas and Yifei Wang for helpful discussions and Chen Zhao for comments on the draft. We also warmly thank Friederike Butt for the highly enjoyable and insightful discussions during her wonderful talk on December 16, by which time this work was already largely complete. The Fudan team has been supported by National Program on Key Basic Research Project of China (Grant No. 2021YFA1400900), the Innovation Program for Quantum Science and Technology of China (Grant No.\  2024ZD0300100), Shanghai Municipal Science and Technology Major Project (Grant No. 26LZ0500100, 25TQ003, 24LZ1400900, 24DP2600100). The Berlin team has been supported by the BMFTR (QSolid, MUNIQC-Atoms, PasQuops), the DFG (CRC 183, BoLaCo, and SPP 2514), the Quantum Flagship (Millenion, PasQuanS2), the Munich Quantum Valley, Berlin Quantum, QuantERA (SDPCode), and
the European Research Council (DebuQC).

\paragraph{Data availability.}
The parity-check matrices of the 2BGA codes in Table~\ref{tab:escape-code-instances} and the circuits simulated in Fig.~\ref{fig:simulation-results} are available on Zenodo: \href{https://doi.org/10.5281/zenodo.25338862}{https://doi.org/10.5281/zenodo.25338862}.

\paragraph{Note on concurrent works.} During the preparation of this manuscript, related works appeared on magic-state preparation in high-rate qLDPC codes via cultivation and code switching in self-dual bicycle chain codes~\cite{Yu2026MagicStateCultivation}, parallel embedding into given host codes~\cite{Butt2026ParallelEmbedding}, and in-place switching in a self-dual code or homomorphic-CNOT teleportation~\cite{Liu2026ParallelEscape}. In contrast, we establish general stabiliser-code conditions and an exact escape-distance formula for in-place escape of arbitrary logical states on the root data qubits alone, without requiring self-duality. These conditions yield Abelian and non-Abelian 2BGA codes whose clustered logical operators are inherited directly from the roots while achieving large code distances and retaining the full root distance in a single escape step.

\bibliography{references}

\clearpage
\section*{End Matter}
\appendix
\setcounter{secnumdepth}{1}
\renewcommand{\appendixname}{EM}

\section{Reversibility and ideal escape distance}
\MakeLinkTarget*{em-escape-reversibility}\label{em:escape-reversibility}

\paragraph{Target measurement outcomes and reversibility.}
Represent the root and target stabilisers by binary spaces $\mathcal S,\mathcal T\subseteq\mathbb F_2^{2n}$ of dimension $r=n-k$, with intersection $\mathcal{I}=\mathcal S\cap\mathcal T$ of dimension $h$. Write $[e,f]$ for the binary symplectic pairing. Choose a signed target stabiliser group whose signs agree with the root group on $\mathcal{I}$, and let $\widehat t$ represent $t\in\mathcal T$. The target outcome record is an element $s$ of the binary dual space $\mathcal T^*$, which selects the projector
\[
 \Pi_{\mathcal T,s}=2^{-r}\sum_{t\in\mathcal T}(-1)^{s(t)}\widehat t .
\]
Sandwiching the target projector between root projectors $\Pi_{\mathcal S}$ eliminates all terms that anticommute with a root check. Equation~\eqref{eq:ip-reversible} leaves just the sum over $\mathcal{I}$, giving
\[
 \Pi_{\mathcal S}\Pi_{\mathcal T,s}\Pi_{\mathcal S}=
 \begin{cases}
  2^{h-r}\Pi_{\mathcal S},&s|_{\mathcal{I}}=0,\\
  0,&s|_{\mathcal{I}}\ne 0.
 \end{cases}
\]
Conversely, if Eq.~\eqref{eq:ip-reversible} fails, some $t\in(\mathcal T\cap\mathcal S^\perp)\setminus \mathcal{I}$ acts as a non-trivial root logical Pauli. Its eigenvalue is revealed by the target record, destroying coherence between its eigenspaces.

Under Eq.~\eqref{eq:ip-reversible}, the pairing between $\mathcal S$ and $\mathcal T$ has rank $r-h$. Since the two spaces have equal dimension, both kernels equal $\mathcal{I}$. In particular, $\mathcal S\cap\mathcal T^\perp=\mathcal{I}$, and every allowed $s$ has the form $s(t)=[c_s,t]$ for some $c_s\in\mathcal S$. Its signed root stabiliser $C_s$ obeys
\[
 C_s\Pi_{\mathcal T,s}\Pi_{\mathcal S}
 =\Pi_{\mathcal T,0} C_s\Pi_{\mathcal S}
 =\Pi_{\mathcal T,0}\Pi_{\mathcal S}.
\]
Thus every branch gives the same normalised isometry, also when tensored with the identity on a reference. Logical preservation therefore does not require postselection on the intrinsically random target outcomes.

\paragraph{Undetected errors and escape distance.}
Set $\mathcal G=\mathcal S+\mathcal T$. The two kernels give $\mathcal G\cap \mathcal G^\perp=\mathcal{I}$. Since $\mathcal G^\perp\cap\mathcal S=\mathcal G^\perp\cap\mathcal T=\mathcal{I}$, the $2k$-dimensional quotient $\mathcal G^\perp/\mathcal{I}$ embeds into, and exhausts, each logical Pauli space. Its representatives commute with the measurement and correction.

An incoming Pauli $e$ shifts the record by $[e,\cdot]$ on $\mathcal T$. Since the allowed outcomes are uniformly distributed, this shift is detectable precisely when it changes a shared stabiliser sign. For $e\in \mathcal{I}^\perp$, all logical commutation signs are preserved exactly when $e\in(\mathcal G^\perp)^\perp=\mathcal G$. This gives the minimum in Eq.~\eqref{eq:ip-descape}. Any non-trivial logical Pauli of either code is undetected and lies outside $\mathcal G$, since
\[
 \mathcal G\cap\mathcal S^\perp=\mathcal S,\qquad
 \mathcal G\cap\mathcal T^\perp=\mathcal T.
\]

\paragraph{CSS rank conditions and the syndrome image.}
For $P\in\{X,Z\}$, identify the pure-$P$ stabiliser supports with binary column spaces $\mathcal S_P$ and $\mathcal T_P$. Let $H_{\mathcal S,P}$ and $H_{\mathcal T,P}$ have rows generating these spaces in the same qubit order, and set $\mathcal{I}_P=\mathcal S_P\cap\mathcal T_P$. The kernel of the root syndrome map on $\mathcal T_P$ contains $\mathcal{I}_P$. Equality for both Pauli types gives Eq.~\eqref{eq:ip-reversible} in the form
\[
 \operatorname{rank}_{\mathbb F_2}
 (H_{\mathcal T,P}H_{\mathcal S,\bar P}^{\mathsf T})
 =\dim\mathcal T_P-\dim \mathcal{I}_P,\quad P=X,Z.
\]
Here $\bar P$ is the opposite type. Redundant rows leave the rank unchanged. Since $\mathcal{I}$ and $\mathcal G$ split by type, any harmful undetected Pauli has a harmful undetected $X$ or $Z$ component of no greater weight.
In what follows, we denote ordinary binary dot-product orthogonality by $\perp_{\mathrm b}$. Taking the orthogonal complement of a sum
and using the reverse kernel identity gives
\[ (\ker H_{\mathcal S,\bar P}+\mathcal T_P)^{\perp_{\mathrm b}}=\mathcal S_{\bar P}\cap\mathcal T_P^{\perp_{\mathrm b}}=\mathcal{I}_{\bar P}.
\]
Thus, a $P$ error is undetected by
the shared checks precisely when it differs from a target check product by a vector of zero root syndrome. Applying $H_{\mathcal S,\bar P}$ gives Eq.~\eqref{eq:ip-syndrome-image}. This argument requires no assumption on the geometry of the logical operators.

\section{Escape distance for disjoint patches}
\label{em:patch-distance}

\paragraph{2BGA checks and the shared logical basis.}
Write $a_g,b_g$ for the coefficients of the group-algebra seeds. With the row convention of Eq.~\eqref{eq:ip-main-ordered},
\[
 A_{g,h}=a_{hg^{-1}},\qquad B_{g,h}=b_{g^{-1}h}.
\]
The transposed blocks therefore give $(gb^*,a^*g)$. Both $AB$ and $BA$ send the basis row $g$ to $agb$ by associativity, without interchanging the seeds.

For $G=C_m\rtimes_\phi Q$, the group projection $x^i q\mapsto q$ induces the algebra map $\pi$ in Eq.~\eqref{eq:ip-coset-parity}. It respects inversion and reduces to $x=1$ in Eq.~\eqref{eq:ip-fibre-parity}. The identity row $(a,b)$ must have even overlap with every patch to commute with the prescribed logical $Z$ operators. Conversely, $\pi(a)=\pi(b)=0$ makes both halves of every check even on every patch.

Let $\ell_i$ be the support indicator of patch $i$, so $X(\ell_i)$ and $Z(\ell_i)$ are its prescribed logical pair. Odd size and disjointness give $\ell_i^{\mathsf T}\ell_j=\delta_{i,j}$. These canonical pairs are independent modulo either stabiliser and complete when the target encodes $2M$ qubits. Hence a target check product commuting with the root is a root stabiliser, as it commutes with every root logical pair. The parity condition applies to the prescribed representatives. Reversibility alone allows other representatives.

\paragraph{Exact patchwise escape distance.}
An undetected $P$ error $e$ flips logical sign $i$ when $\ell_i^{\mathsf T}e=1$. For a fixed $c\in\mathcal C_P$, the least weight with this constraint is $\nu_i+\sum_{j\ne i}w_j$. The patches are disjoint, and adding $\ell_i$ toggles parity at fixed syndrome, so the local minima are simultaneously attainable. Minimising over $i,c,P$ gives Eq.~\eqref{eq:ip-patch-distance}. The zero syndrome $c=0$ contributes $d_{\mathrm{root}}$.

\begin{table*}[t]
\caption{Selected 2BGA targets that preserve the full root distance during ideal escape. Each $\code{n,k,d_{\mathcal T}}$ target receives $k$ patches of the indicated root code. The native checks have weight $w$, and $h=\dim \mathcal{I}_X=\dim \mathcal{I}_Z$ counts independent shared checks per Pauli type. The last two columns list the indices of the nonzero seed coefficients.}
\label{tab:escape-code-instances}
\centering
\small
\setlength{\tabcolsep}{3pt}
\renewcommand{\arraystretch}{1.13}
\begin{tabular*}{\textwidth}{@{\extracolsep{\fill}}llccccll@{}}
\toprule
Root patch & Target & $G$ & $w$ & $h$ & $d_{\mathrm{escape}}$ & $\operatorname{supp}(a)$ & $\operatorname{supp}(b)$ \\
\midrule
Steane $\code{7,1,3}$ & $\code{42,6,7}$ & $C_7\times C_3$ & 8 & 9 & 3 & $\{8,12,15,17\}$ & $\{8,9,18,19\}$ \\
\midrule
Colour $\code{17,1,5}$ & $\code{136,8,12}$ & $C_{17}\rtimes C_4$ & 10 & 24 & 5 & $\{1,16\}$ & $\{1,6,9,15,18,33,34,41\}$ \\
 & $\code{170,10,17}$ & $C_{17}\times C_5$ & 10 & 24 & 5 & $\{0,5,17,18,37,50\}$ & $\{1,16,25,30\}$ \\
\addlinespace[3pt]
Colour $\code{19,1,5}$ & $\code{190,10,19}$ & $C_{19}\times C_5$ & 10 & 45 & 5 & $\{5,14,58,75\}$ & $\{47,48,63,70,78,93\}$ \\
 & $\code{228,12,19}$ & $C_{19}\times S_3$ & 10 & 54 & 5 & $\{9,10,26,31,81,90\}$ & $\{1,18,27,30\}$ \\
\midrule
Golay $\code{23,1,7}$ & $\code{92,4,13}$ & $C_{23}\times C_2$ & 8 & 22 & 7 & $\{0,1\}$ & $\{0,3,28,31,33,40\}$ \\
 & $\code{184,8,19}$ & $C_{23}\times C_4$ & 8 & 44 & 7 & $\{0,1\}$ & $\{0,13,26,32,47,49\}$ \\
 & $\code{230,10,23}$ & $C_{23}\times C_5$ & 10 & 55 & 7 & $\{0,1\}$ & $\{0,10,30,38,48,61,72,78\}$ \\
\bottomrule
\end{tabular*}
\end{table*}

\paragraph{Local syndrome and parity weights.}
For the opposite-type patch check matrix $H_i$, define the minimum weight at fixed syndrome $s$ and parity $p\in\mathbb F_2$ by
\[
 f_i(s,p)=
 \min_{\substack{H_i e=s\\\mathbf1^{\mathsf T}e=p}}
 \operatorname{wt}(e).
\]
Then $w_i(s)=\min_p f_i(s,p)$ and $\nu_i(s)=f_i(s,1)$. The zero syndrome has $(w,\nu)=(0,d_{\mathrm{root}})$. The table gives the numbers of nonzero syndromes with each remaining pair for the roots specified in EM~\ref{em:code-instances}; the counts apply to either Pauli sector.
\begingroup
\small
\setlength{\arraycolsep}{4pt}
\[
\begin{array}{c|rrrr}
\text{Root}&(1,1)&(2,3)&(2,5)&(3,3)\\ \hline
\code{7,1,3}&7&0&0&0\\
\code{17,1,5}&17&98&0&140\\
\code{19,1,5}&19&129&18&345\\
\code{23,1,7}&23&0&253&1771
\end{array}
\]
\endgroup
For the 17-qubit colour code and the Golay code, $\nu_i=w_i$ for odd $w_i$ and $\nu_i=d_{\mathrm{root}}-w_i$ for even $w_i$. Consider $0<W(c)<d_{\mathrm{root}}$. An odd $w_i$ immediately gives a harmful error of weight $W(c)$. Otherwise every nonzero local minimum weight $w_i$ equals two. If there are $j$ such patches, the least harmful weight is
\[
 2j+d_{\mathrm{root}}-4.
\]
Thus, $j\ge 2$ is necessary and sufficient for this syndrome to retain the root distance. Since $2j<d_{\mathrm{root}}$, only $(2,2)$ is allowed at distance five, with $(2,2,2)$ also allowed at distance seven. We treat the 19-qubit patch separately since 18 of its syndromes have $(w_i,\nu_i)=(2,5)$.

\section{Selected 2BGA constructions}
\MakeLinkTarget*{em-code-instances}\label{em:code-instances}

The whole-patch logical operators give $d_{\mathcal T}\le m$ for patches of size $m$. Three entries in Table~\ref{tab:escape-code-instances} attain this bound at fixed $k=10$ and $w=10$. The 17- and 19-qubit colour codes give target distances 17 and 19 at escape distance five. The Golay code gives target distance 23 at escape distance seven.

\paragraph{Seed and qubit conventions.}
Within each block, index $mj+i$ denotes $x^i t_j$, starting at zero. For cyclic patch labels take $t_j=y^j$. For the $C_7\rtimes C_3$ example in Fig.~\ref{fig:t-cz-injection}, $yxy^{-1}=x^2$.
For the $C_{17}\rtimes C_4$ example in Table~\ref{tab:escape-code-instances}, $yxy^{-1}=x^{-1}$. For $S_3$ take $(t_j)=(1,r,r^2,s,sr,sr^2)$ with $r^3=s^2=1$ and $srs=r^{-1}$. The construction in Fig.~\ref{fig:t-cz-injection} gives $a=1+x$ and $b=1+x+(1+x^3)y+(x+x^{-1})y^2$. Equation~\eqref{eq:ip-main-ordered} fixes the multiplication order.

\paragraph{Root checks and placements.}
The $X$ and $Z$ checks use the same supports. For the Steane and Golay patches use $B_m+j$ modulo $m$, with $0\le j\le(m-3)/2$ and
\[
 B_7=\{0,1,2,4\},\quad B_{23}=\{0,2,5,8,9,10,11,12\}.
\]
For the 19-qubit colour code the placed checks are the coefficient vectors of
\[
 (1+x+x^2+x^4)^9(x^i+x^{-i})\bmod (x^{19}-1),\quad 1\le i\le 9.
\]
For the 17-qubit patch the face supports $\Omega_j^{(17)}$, read across rows from $j=1$ to $8$, are
\[
\begin{array}{@{}ll@{}}
 \{0,1,2,3\} & \{0,2,4,5\}\\
 \{2,3,5,6,9,10,13,14\} & \{4,5,8,9\}\\
 \{6,7,10,11\} & \{7,11,15,16\}\\
 \{8,9,12,13\} & \{10,11,14,15\}.
\end{array}
\]
The images $i=\sigma(v)$ of $v=0,\ldots,16$ for the 170-qubit target are
\begingroup\small
\[
\begin{aligned}
 \sigma_L&=(5,4,2,13,10,7,0,6,8,14,3,1,15,16,9,11,12),\\
 \sigma_R&=(6,7,1,11,8,15,2,4,12,0,5,13,16,14,9,3,10).
\end{aligned}
\]
\endgroup
For the 136-qubit target, start on both blocks with
\begingroup\small
\[
 \sigma=(0,1,15,16,2,6,3,4,5,11,7,9,14,12,13,10,8).
\]
\endgroup
Add 12 modulo 17 to its images on odd $j$ on the left and even $j$ on the right.

\paragraph{Checking the escape distance.}
For each Pauli type, group all supports of weight at most $(d_{\mathrm{root}}-1)/2$ by their syndrome under the shared checks of the opposite type. Within each group the patch parities agree for every entry in Table~\ref{tab:escape-code-instances}. For example, the 170-qubit target gives $14{,}536$ supports and $14{,}156$ distinct syndromes in each sector. In either sector, an undetected error of weight below $d_{\mathrm{root}}$ splits into two such supports with equal syndrome and hence has even parity on every patch. A minimum-weight root logical gives the matching upper bound.

\section{Patch preparation and joint 3D-to-2BGA escape}
\label{em:state-preparation}

\paragraph{Growth from a Steane seed.}
The checks on $\Omega_5^{(17)},\Omega_6^{(17)}$ and $\Omega_8^{(17)}$ generate a Steane code on $\{6,7,10,11,14,15,16\}$. Initialise the remaining qubits as $|\Phi^+\rangle$ Bell pairs on $(0,2)$, $(1,3)$, $(4,5)$, $(8,9)$ and $(12,13)$. Products of their stabilisers supply the checks on $\Omega_1^{(17)},\Omega_2^{(17)},\Omega_4^{(17)}$ and $\Omega_7^{(17)}$. Measuring $X(\Omega_3^{(17)})$ and $Z(\Omega_3^{(17)})$ supplies the octagonal face and completes the root checks. The whole-patch logical $X$ and $Z$ differ from their seed representatives only by products of Bell-pair stabilisers.

\paragraph{Logical-state transfer to a planar face.}
Let $B$ be the retained face and $E$ the bulk in Fig.~\ref{fig:ip-escape}. Suppose the 3D patch's $X$ stabiliser space $C$ restricts to the face $X$ stabiliser space $C_B$ and that $(\ell,0)$ represents logical $X$ with $\ell$ a face logical $X$. For logical bit $b\in\{0,1\}$, the associated CSS encoding is
\[
 V|b\rangle=|C|^{-1/2}\!\sum_{(u,v)\in C}
 |u+b\ell\rangle_B|v\rangle_E .
\]
Set $K=\{v:(0,v)\in C\}$. Measuring $E$ in the $X$ basis with outcome vector $\boldsymbol\mu$ multiplies each summand by $2^{-|E|/2}(-1)^{\boldsymbol\mu\cdot v}$. Summing over a coset of $K$ gives zero unless $\boldsymbol\mu\perp_{\mathrm b}K$. Otherwise $\boldsymbol\mu\cdot v$ depends only on $u$ and defines a linear functional on $C_B$. Since $\ell\notin C_B$, we can extend the functional to vanish on $\ell$. Write it as $z_{\boldsymbol\mu}\cdot u$. For the face encoding $V_B$ this gives
\[
 {}_E\langle \boldsymbol\mu_X|V=
 2^{-(|E|-\dim K)/2} Z_B(z_{\boldsymbol\mu})V_B .
\]
The same factor multiplies both logical amplitudes.

For the $\code{15,1,3}$ tetrahedral code, label the qubits by the nonzero vectors of $\mathbb F_2^4$ and use the four coordinate functions as $X$ checks. The $Z$ check space is $(C+\operatorname{span}\{\mathbf 1\})^{\perp_{\mathrm b}}$. Each nonzero word of $C$ has weight eight. The computational strings in $|0\rangle_L$ thus have weights 0 or 8, and their complements in $|1\rangle_L$ have weights 15 or 7. Consequently $(T^\dagger)^{\otimes 15}$ acts as logical $T$.

The face consists of $(u,0)$ with $u\in\mathbb F_2^3\setminus\{0\}$, and the bulk of $(u,1)$ with $u\in\mathbb F_2^3$. Restriction gives the Steane checks. The fourth coordinate function gives the all-bulk check, so the all-qubit logical $X$ can be supported on the face by multiplying by this check. Thus $\boldsymbol\mu$ has even parity and $z_{\boldsymbol\mu}$ can be any even face vector with Steane syndrome $\sum_u \mu_u u$. The branch amplitude is $2^{-7/2}$.

\paragraph{Joint bulk readout and target measurement.}
Bulk measurements and target checks act on disjoint qubits, so their projectors commute. Concatenate the face corrections into $z$. Passing $Z(z)$ through the target projector shifts the $X$ outcomes by $H_Xz$ and leaves the $Z$ outcomes unchanged. Relabel the outcomes accordingly and track $Z(z)$ before applying the escape correction. This yields the same logical map as first reducing each patch to its face. Commutation alone gives no lower bound on the distance against errors present before bulk readout.

\paragraph{Joint escape from six tetrahedral patches.}
Consider six $\code{15,1,3}$ patches and the $\code{42,6,7}$ target in Table~\ref{tab:escape-code-instances}. Label the face qubits, in order, by the columns of the Steane matrix specified in EM~\ref{em:code-instances}. Include all 48 bulk $X$ measurements in the target stabilisers on the 90 qubits. The whole-face $X$ and $Z$ are common logical representatives, so face parities give the logical signs. Intersecting the two check spaces by type gives shared ranks 15 for $X$ and 9 for $Z$. In each sector, every face column of the opposite-type shared checks is nonzero and differs from every bulk column and every column on another face. Thus every undetected error of weight at most two has even parity on each face. On any one face, $Z_0Z_1Z_5$ commutes with the root $X$ checks because the corresponding Steane columns sum to zero. It is therefore undetected by the shared checks, while its odd face parity makes it logically non-trivial. This weight-three witness establishes that the joint ideal escape distance is three.

\section{Feed-forward corrections for logical gates}
\label{em:gate-corrections}

\paragraph{Corrections for diagonal gates.}
For identical CSS blocks, transversal CNOT copies $X$ supports from control to target and $Z$ supports in reverse. This preserves the stabilisers and couples corresponding logical pairs in Figs.~\ref{fig:t-cz-injection} and~\ref{fig:addressable-h}. Operators in the following correction formulas act on logical qubits.

For a diagonal layer of logical $T$, $S$ and $\mathrm{CZ}$ gates, let the integers $a_i,b_i$ count the $T,S$ gates on qubit $i$, and let $N(i)$ be
its set of $\mathrm{CZ}$ partners. Writing $U|\mathbf x\rangle=u(\mathbf x)|\mathbf x\rangle$, the phase needed after outcome $\mathbf m$ is $u(\mathbf x)/u(\mathbf x\oplus\mathbf m)$. Using $x_i\oplus m_i=x_i+m_i-2x_im_i$ in the single-qubit phases and expanding the pair phases modulo two gives, up to a scalar phase, the correction
\[
 \prod_i S_i^{a_i m_i}
 Z_i^{b_i m_i+\sum_{j\in N(i)}m_j}.
\]
The $Z_i$ exponent is evaluated modulo two and gives the crossed corrections in Fig.~\ref{fig:t-cz-injection}.

\paragraph{Corrections for Hadamard gates.}
In the middle layer of Fig.~\ref{fig:addressable-h} the resource controls the CNOT. Projecting $|{-}i\rangle=(|0\rangle-i|1\rangle)/\sqrt2$ onto the $X$ outcome $(-1)^s$ after coupling gives the live qubit the operator
\[
 A_s=\tfrac12\bigl(I-i(-1)^sX\bigr),\qquad
 X^s A_s=\frac{i^s}{\sqrt2}R_X(\pi/2).
\]
A control in $|0\rangle$ instead gives $I/\sqrt2$ for either outcome. Write $R=R_X(\pi/2)$ and let $r,t$ be the readouts in the first and last $S$ layers. Omitting the intermediate corrections leaves the selected qubit with
\[
 Z^t S X^s R Z^r S\ \propto\ X^{r\oplus s}Z^{s\oplus t}H .
\]
Indeed, $SXS^\dagger=Y$, $SRZ R^\dagger S^\dagger=X$ and $SRS=H$. The resulting Pauli update holds by linearity on entangled inputs. Conjugating $\mathrm{CZ}$ by $H$ on one partner gives CNOT, completing the universal set $\{H,T,\mathrm{CNOT}\}$.

\section{Homomorphic teleportation and circuit fault bounds}
\MakeLinkTarget*{em-homomorphic-teleportation}\label{em:homomorphic-teleportation}

\paragraph{Equivalence at fixed qubit placement.}
Use binary support columns as in EM~\ref{em:escape-reversibility} and absorb known stabiliser signs into the Pauli frames. Conjugating root $X$ and target $Z$ stabilisers through the CNOTs gives the two conditions for a homomorphic coupling~\cite{Huang2023HomomorphicMeasurements,xu2024fastparallelizablelogicalcomputation},
\[
 F\mathcal S_X\subseteq\mathcal T_X,\qquad
 F^{\mathsf T}\mathcal T_Z\subseteq\mathcal S_Z.
\]
The second condition sends every root logical $X$ support to a vector commuting with $\mathcal T_Z$, and the first makes the image independent of the representative. The logical rank is the rank of the induced map
\[
 F_*\colon\mathcal S_Z^{\perp_{\mathrm b}}/\mathcal S_X
 \longrightarrow \mathcal T_Z^{\perp_{\mathrm b}}/\mathcal T_X.
\]
Equation~\eqref{eq:ip-hom-compat} imposes an additional constraint on the physical supports. In particular, $F$ fixes $\mathcal T_Z^{\perp_{\mathrm b}}$ pointwise and $F^{\mathsf T}$ fixes $\mathcal S_X^{\perp_{\mathrm b}}$ pointwise.

Suppose first that escape is reversible. By EM~\ref{em:escape-reversibility}, the binary pairing of $\mathcal S_X$ with $\mathcal T_Z$ has kernels $\mathcal{I}_X$ and $\mathcal{I}_Z$. Its matrix $V^{\mathsf T}U$ on the chosen complements is therefore square and nonsingular. The map in Eq.~\eqref{eq:ip-homomorphic} satisfies Eq.~\eqref{eq:ip-hom-compat} and obeys $FU=0$ and $F^{\mathsf T}V=0$. Since the shared checks are fixed, this gives
\[
 F\mathcal S_X=\mathcal{I}_X,\qquad F^{\mathsf T}\mathcal T_Z=\mathcal{I}_Z.
\]
If the complements are empty, take $F=\mathrm{Id}_n$. The common logical $X$ operators propagate forwards unchanged and their conjugate $Z$ operators propagate backwards unchanged. These pairs span the logical Pauli space by EM~\ref{em:escape-reversibility}, so the coupling implements a logical CNOT on each pair of corresponding qubits. For root input $\sum_{\mathbf x\in\mathbb F_2^k}\alpha_{\mathbf x}|\mathbf x\rangle_L$, logical $X$ readout $\mathbf m\in\mathbb F_2^k$ leaves the target in $\sum_{\mathbf x}(-1)^{\mathbf m\cdot\mathbf x}\alpha_{\mathbf x}|\mathbf x\rangle_L$. The correction $Z_L(\mathbf m)$ recovers the input, including when the coefficients are vectors on a reference system.

For the converse, let $F$ be homomorphic and satisfy Eq.~\eqref{eq:ip-hom-compat}, with $F_*$ of rank $k$. Every $z\in\mathcal T_Z\cap\mathcal S_X^{\perp_{\mathrm b}}$ obeys $z=F^{\mathsf T}z\in\mathcal S_Z$. Similarly, any $x\in\mathcal T_X\cap\mathcal S_Z^{\perp_{\mathrm b}}$ obeys $Fx=x\in\mathcal T_X$, so $F_*[x]=0$. Injectivity then gives $x\in\mathcal S_X$. Together these inclusions prove Eq.~\eqref{eq:ip-reversible}.

\paragraph{Propagation of incoming data errors.}
For any such coupling, $F^{\mathsf T}\mathcal T_Z$ lies in both check spaces and contains $\mathcal{I}_Z$, since $F^{\mathsf T}$ fixes $\mathcal{I}_Z$. Hence $F^{\mathsf T}\mathcal T_Z=\mathcal{I}_Z$. An incoming $X(e)$ propagates to $X(e)\otimes X(Fe)$. The first factor contributes only a phase for each root readout. On the target,
\[
 \begin{aligned}
 Fe\in\mathcal T_Z^{\perp_{\mathrm b}} &\iff e\in \mathcal{I}_Z^{\perp_{\mathrm b}},\\
 Fe\in\mathcal T_X &\iff e\in\mathcal S_X+\mathcal T_X.
 \end{aligned}
\]
The first line follows by transposing $F$. For the second, $F$ maps $\mathcal S_X$ into $\mathcal T_X$ and fixes $\mathcal T_X$, while $Fe+e\in\mathcal S_X$ gives the converse. This last identity also gives the same commutators with every common logical $Z$. Thus the least weight of an incoming $X$ error that passes all checks and acts non-trivially is precisely $d_{\mathrm{escape},X}$.

\paragraph{Upper bounds on circuit fault distance.}
Define the circuit fault distance as the minimum number of faulty locations that produce a non-trivial logical Pauli, an otherwise valid measurement record and zero final target syndrome. After the last trusted root checks, assume a network of CNOTs from root to target with no intermediate checks, followed by root readout and target syndrome extraction. Allow an arbitrary two-qubit Pauli after a faulty CNOT. A minimum-weight harmful incoming $X$-error support $e$ uses no zero column of $F$, since deleting that coordinate leaves $Fe$ unchanged. At the first CNOT on each selected control, a fault $X\otimes X$ immediately after the gate is equivalent to $X$ on that control immediately before it. These distinct faults reproduce the incoming error for any gate order, with all remaining locations fault-free. Hence $d_{\mathrm{fault}}^{\rightarrow}\le d_{\mathrm{escape},X}$.

For the dual circuit, construct $F_Z$ by exchanging $X$ and $Z$ in Eq.~\eqref{eq:ip-homomorphic}. Initialise the target in $|+\rangle_L^{\otimes k}$ and use it as the control block with incidence matrix $F_Z^{\mathsf T}$. Read out the root in $Z$ and update the target $X$ frame. A root $Z(e)$ now induces $Z(F_Z e)$ on the target. The first gate on each affected root qubit admits the fault $Z\otimes Z$, giving $d_{\mathrm{fault}}^{\leftarrow}\le d_{\mathrm{escape},Z}$.

For in-place escape, $d_{\mathrm{fault}}^{\mathrm{ip}}\le d_{\mathrm{escape}}$ whenever one fault per affected qubit can realise the incoming Pauli of Eq.~\eqref{eq:ip-descape}. This holds, for example, for direct target extraction with a data--ancilla CNOT at each qubit's first interaction and the same Pauli fault model. Each root in Table~\ref{tab:escape-code-instances} has equal $X$ and $Z$ distances. Both sector minima are bounded above by the corresponding root distances (EM~\ref{em:escape-reversibility}) and their minimum equals $d_{\mathrm{root}}$ for the listed placements. Thus
\[
 \max\{d_{\mathrm{fault}}^{\mathrm{ip}},d_{\mathrm{fault}}^{\rightarrow},d_{\mathrm{fault}}^{\leftarrow}\}
 \le d_{\mathrm{escape}}=d_{\mathrm{root}}.
\]
Other fault patterns may lower the achieved distances.

\paragraph{Dependence on qubit placement.}
Keep the $\code{170,10,17}$ target of Table~\ref{tab:escape-code-instances} but use the identity placement $\sigma_L=\sigma_R=\mathrm{id}$. The whole-patch logical pairs survive, but only six independent checks of each Pauli type are shared by root and target. On the left block, the shared $Z$-check column at $x^3$ vanishes. The shared $X$-check columns are nonzero in both blocks, but the two left-block columns at $1$ and $x^{13}y^3$ coincide. Thus an $X$ error on $x^3$ and a pair of $Z$ errors on
$1$ and $x^{13}y^3$ evade the respective checks. Each error has odd parity on at least one patch, giving
\[
 d_{\mathrm{escape},X}=1,\qquad d_{\mathrm{escape},Z}=2.
\]
The root and target code distances are unchanged.

\section{Circuit-level simulation and decoding}
\MakeLinkTarget*{em-simulation-methods}\label{em:simulation-methods}

We simulate the preparation of a full block of logical $|T\rangle$ states, from the first cultivation attempt to the end of in-place escape. For both block sizes, the points plotted in Fig.~\ref{fig:simulation-results} use a closed measurement record (the noisy stabiliser rounds plus an ideal final syndrome) for postselection. Table~\ref{tab:simulation-routes} also reports open results for both block sizes, in which the decision to keep a block uses only noisy measurements available during the protocol.

\paragraph{Sampling cultivation and escape.}

We simulate non-Clifford preparation separately on each patch, retaining its logical amplitudes and residual Pauli error for the Clifford escape circuit. Ref.~\cite{Sahay2026FoldTransversal} used a similar separation for surface-code cultivation.
We use circuit-level depolarising noise (SD6) at $p=10^{-3}$, including errors on idle qubits~\cite{Gidney2021HoneycombMemory}. The companion escape circuits are supplied in {Stim} format~\cite{Gidney2021Stim}. We sample faults independently at physical locations. At a faulty depolarising location we draw one of the three or fifteen nonidentity Paulis uniformly for a one- or two-qubit operation, respectively. This preserves the correlations between detector flips caused by the same fault. Reset and measurement faults flip the prepared or reported bit in the relevant basis. For runs of locations with the same $p$, we sample the distance $D$ to the next fault using $\Pr(D\le d)=1-(1-p)^d$ and 128-bit cumulative probabilities.

We repeat cultivation independently on each patch until it passes its verification checks. For each sampled fault pattern, we contract the non-Clifford circuit, sample measurement branches with their Born probabilities and retain the normalised logical amplitudes and residual Pauli support. Keeping both complex amplitudes preserves the relative phase needed to evaluate the fidelity with $|T\rangle$. For the six-state runs we tabulate the 2D contractions and use a Walsh--Hadamard transform for the tetrahedral patches. For the ten-state runs the 2D route grows a seven-qubit seed to 17 qubits, while the 3D route transfers the state of a 49-qubit patch to a 17-qubit face.

One attempt at escape starts when all $k$ patches are ready. We write $N$ for the number of accepted blocks, which supply $kN$ output states. We measure the target checks for three rounds at $k=6$ and five rounds at $k=10$. The escape circuit is Clifford, so we precompute the changes in detector and logical bits due to each possible Pauli fault. We add these binary vectors to the contributions from the incoming patch errors modulo two. The 42-qubit circuits contain $1{,}512$ (2D) or $1{,}560$ (3D) escape fault locations. The 170-qubit circuit contains $11{,}900$ locations with $134{,}300$ possible nonidentity outcomes in total. Blocks failing the first-round parity tests are discarded before decoding.

\begin{table}[tb]
\caption{Postselection and cost per delivered $|T\rangle$ state at $p=10^{-3}$. The 3D and 2D routes correspond to one-step 3D-to-2BGA escape and 2D colour-code cultivation followed by escape, respectively; each accepted block contributes $k$ outputs. Here $p_{\mathrm{cult}}$ is the per-patch cultivation acceptance rate (patches retry independently until ready) and $p_{\mathrm{esc}}$ is the escape acceptance rate conditional on all $k$ patches being ready. We also report the number $N$ of accepted blocks, the volume $Q_T$ in qubit$\cdot$layers per output, and the mean infidelity $\bar\varepsilon_T$ with 95\% uncertainty intervals (the group unit applies only to $\bar\varepsilon_T$). For both block sizes, Fig.~\ref{fig:simulation-results} shows the closed rows, while the open rows use only noisy measurements with zero postselection on the ideal terminal round.}
\label{tab:simulation-routes}
\centering
\footnotesize
\setlength{\tabcolsep}{2pt}
\begin{tabular}{@{}llrrrrr@{}}
\toprule
Route & Sel. & $p_{\mathrm{cult}}$ & $p_{\mathrm{esc}}$ & $N$ & $Q_T$ & $\bar\varepsilon_T$ \\
\midrule
\multicolumn{7}{@{}l}{$\code{42,6,7}$, three rounds (infidelity in $10^{-8}$)}\\[2pt]
3D & Closed & $92.3\%$ & $51.9\%$ & $6.96{\times}10^{7}$ & $932.9$ & $14.85\pm4.09$ \\
2D & Closed & $88.2\%$ & $56.3\%$ & $7.56{\times}10^{7}$ & $972.8$ & $4.85\pm2.48$ \\
3D & Open & $92.3\%$ & $47.9\%$ & $6.43{\times}10^{7}$ & $1\,010.0$ & $41.36\pm9.51$ \\
2D & Open & $88.2\%$ & $52.0\%$ & $6.98{\times}10^{7}$ & $1\,053.1$ & $31.50\pm8.73$ \\
\midrule
\multicolumn{7}{@{}l}{$\code{170,10,17}$, five rounds (infidelity in $10^{-10}$)}\\[2pt]
3D & Closed & $57.7\%$ & $18.0\%$ & $4.51{\times}10^{10}$ & $18\,933$ & $1.009\,[0.736,1.350]$ \\
2D & Closed & $29.4\%$ & $16.6\%$ & $3.01{\times}10^{10}$ & $36\,395$ & $0.931\,[0.619,1.345]$ \\
3D & Open & $57.7\%$ & $9.0\%$ & $2.24{\times}10^{10}$ & $36\,405$ & $1.092\,[0.624,1.773]$ \\
2D & Open & $29.4\%$ & $8.3\%$ & $1.50{\times}10^{10}$ & $71\,520$ & $0.735\,[0.353,1.352]$ \\
\bottomrule
\end{tabular}
\end{table}

\paragraph{Decoding the six-state blocks.}
We sample $2^{27}$ escape attempts per route using a check-measurement schedule that preserves the full memory distance $d=7$. We require a vanishing first-round syndrome and decode the $X$ and $Z$ sectors separately. A fault hypothesis has cost equal to the sum of the log odds $\ln[(1-p_i)/p_i]$ of its constituent faults of probability $p_i$, rounded in units of $1/256$ nat. For each syndrome, we compare the least cost $E_{P,0}$ found in sector $P$ with the lowest cost $E_{P,1}$ found for a different logical Pauli at the same syndrome. We set $E_{P,1}=\infty$ if no competitor is found. With $L_P$ the sector cutoff on the competing cost, the confidence gap in nats is
\[
 g=\min_{P\in\{X,Z\}}\bigl[\min\{L_P,E_{P,1}\}-E_{P,0}\bigr].
\]
We tabulate all hypotheses through weight three with zero net first-round syndrome, including cancellations. On a lookup miss, we branch on faults incident on an unsatisfied check and look up the residual syndrome. This bounded search reaches weight six. A binary right inverse supplies a consistent solution for any remaining syndrome.

The closed test requires $g\ge6$ using all 126 syndrome bits, including the terminal round. The open test requires $g\ge9$ using only the 84 noisy bits, 42 per sector. For this test the competing costs are precomputed over possible terminal completions. The observed completion is withheld from the acceptance decision. Both the record and the threshold therefore change between these two tests.

\paragraph{Decoding the ten-state blocks.}
After first-round preselection, we screen the two-round (228-bit) and five-round (738-bit) noisy detector records for low-weight fault patterns with conflicting logical actions using a meet-in-the-middle search. We then apply sum-product belief propagation (BP)~\cite{Kschischang2001SumProduct} to the full 908-detector graph (454 per sector), comprising 738 noisy detectors from the five stabiliser rounds and 170 ideal terminal checks. The decoder first performs up to four sweeps on the separate sectors and, if needed, up to six on the joint graph, which includes faults affecting both sectors. We store log-likelihood ratios as signed eight-bit integers in units of $1/8$ and use Q28 lookup tables with 32-bit sums at the check nodes. The respective integer margin thresholds are 24 and 8. We certify a candidate when it meets the margin, reproduces all 908 detector bits and passes the joint parity checks. With deterministic perturbations included, about $1.1$--$1.4$ in $10^6$ screened blocks fail to certify in fast BP. Discarding those uncertified blocks yields the closed rows in Table~\ref{tab:simulation-routes}, since fast BP inspects the full 908-detector record including the ideal terminal checks. For the open rows in Table~\ref{tab:simulation-routes}, we require a vanishing first-round syndrome and never discard blocks based on BP or terminal checks: any block not certified by fast BP is resolved via FP64 Relay-BP~\cite{Muller2025RelayBP} and ordered-statistics decoding (OSD-CS-10)~\cite{Roffe2020OSD}.

\paragraph{Infidelity and statistical uncertainty.}
For accepted block $b$, the difference modulo two between the simulated and inferred logical Pauli bits gives the residual correction on each output $j$. Let $(\alpha_{bj},\beta_{bj})$ be its amplitudes after this correction. Projecting onto the state orthogonal to $|T\rangle$ gives
\[
 \varepsilon_{bj}=\tfrac12\bigl|\alpha_{bj}-e^{-i\pi/4}\beta_{bj}\bigr|^2,\qquad
 \bar\varepsilon_T=\frac{1}{kN}\sum_{b=1}^N\sum_{j=1}^k\varepsilon_{bj}.
\]
The error rates in Fig.~\ref{fig:simulation-results} refer to this mean infidelity per output. We evaluate the overlaps in double precision and set values below $10^{-25}$ to zero. Conditional on the sampled trajectory, the outputs are a product state. The probability that at least one output fails a projective test is then $1-\prod_j(1-\varepsilon_{bj})$. Averaging this quantity over blocks retains correlations induced by the common escape circuit.

For six outputs we accumulate the first two moments of $w_b=\sum_j\varepsilon_{bj}/k$ with fixed-radix integer accumulators. The plotted half-width is $1.96\sqrt{(\overline{w^2}-\bar w^2)/N}$, treating each block as one sample. For ten outputs we combine double-precision sums over batches of $2^{17}$ attempts. On a separate random stream we sample the projective block test above, obtaining $c=45$ (closed) and $c=16$ (open) failures for the 3D route, and $c=28$ (closed) and $c=10$ (open) failures for the 2D route. Because the surviving failures in these policies are predominantly single-output errors, we multiply the endpoints of the 95\% Garwood interval~\cite{Garwood1936Poisson} for the Poisson mean count by $\bar\varepsilon_T/c$ to obtain an approximate interval for the mean infidelity per state.

\paragraph{Spacetime cost.}
One active physical qubit for one circuit layer contributes one qubit$\cdot$layer. Each native reset and measurement (including $R_X$ and $M_X$) takes one layer. We sum the cost of every cultivation attempt, including failed attempts up to their stopping point, and of every escape round executed. Dividing this total by $kN$ gives $Q_T$. In particular, a six-state block incurs $840$ qubit$\cdot$layers through the first-round test (which $55.4\%$ of 3D and $60.2\%$ of 2D blocks pass) and a further $1{,}680$ only if it passes. The corresponding per-patch cultivation acceptance rates $p_{\mathrm{cult}}$ and conditional escape acceptance rates $p_{\mathrm{esc}}$ for both block sizes are summarised in Table~\ref{tab:simulation-routes}.

\end{document}